\documentclass[prx,twocolumn,showpacs,amsmath,amssymb,superscriptaddress,floatfix,reprint,nofootinbib]{revtex4-2}
\usepackage{macros}
\makeatletter
\def\l@subsubsection#1#2{}
\makeatother

\makeatletter

\renewcommand\onecolumngrid{% <<<<<<
\do@columngrid{one}{\@ne}%
\def\set@footnotewidth{\onecolumngrid}% <<<<<<<<<<<<<<<<
\def\footnoterule{\kern-6pt\hrule width 1.5in\kern6pt}%
}

\renewcommand\twocolumngrid{% <<<<<<
		\def\footnoterule{% restore rule
		\dimen@\skip\footins\divide\dimen@\thr@@
		\kern-\dimen@\hrule width.5in\kern\dimen@}
		\do@columngrid{mlt}{\tw@}
}%

\makeatother
\newcommand{\com}[1]{\mrm{Com}^{(k)}_{#1}}

\usepackage{orcidlink}
\usepackage{booktabs}

\begin{document} % MARK: TITLE / ABS

\title{
The Algebraic Geometry of Frustration-Free Ferromagnets:\\
From Ground State Manifolds to Unitary Designs
}

\date{\today}
\author{Marco Lastres\,\orcidlink{0009-0004-3963-2985}\,}
\email{marco.lastres@tum.de}
\affiliation{Technical University of Munich, TUM School of Natural Sciences, Physics Department, 85748 Garching, Germany}
\affiliation{Munich Center for Quantum Science and Technology (MCQST), Schellingstr. 4, 80799 M\"unchen, Germany}
\author{Sanjay Moudgalya\,\orcidlink{0000-0002-3836-9896}\,}
\email{sanjay.moudgalya@gmail.com}
\affiliation{Department of Theoretical Physics, Tata Institute of Fundamental Research, Mumbai 400005, India}
\begin{abstract}
We study the ground states of frustration-free Hamiltonians and give simple sufficient algebraic conditions for determining whether the ground state space is spanned by a (generally continuous) family of uniform product states, i.e., product states with the same single-site state on every site.
We call such Hamiltonians \textit{ferromagnets}, by analogy with the spin-$1/2$ Heisenberg ferromagnet, whose ground state space is spanned by uniform products of spin-coherent states parametrized by the Bloch sphere; there this sphere is referred to as the \textit{ground state manifold} of the system.
In general, the ground state manifold of a ferromagnetic Hamiltonian is not always smooth and forms a complex projective variety, potentially with singularities, and we develop an algebraic geometry based mathematical framework to compute it efficiently from the local terms of the Hamiltonian.
As our main application, we study $k$-commutants of unitary ensembles generated by local gate sets, which map to frustration-free ground spaces of effective Hamiltonians on $k$ replicas of the Hilbert space.
Our framework rigorously determines the structure of the resulting $k$-commutant manifolds and can be used to establish whether such ensembles form unitary $k$-designs, or their symmetric generalizations for any on-site symmetry.
This complements our recent work [arXiv:2608.11297], which showed that in random unitary ensembles with continuous symmetries that form symmetric $k$-designs, the geometry of the $k$-commutant controls the dynamics of many observables.
Altogether, our results provide a systematic route to characterize uniform product ground states and derive the geometry of $k$-commutants of locally generated unitary ensembles.
\end{abstract}
\maketitle
\onecolumngrid
\tableofcontents

\section{Introduction}
Frustration-free Hamiltonians are local Hamiltonians whose ground states are also simultaneously the ground states of every local term, and they have played a central role in quantum many-body physics~\cite{Tasaki,cirac2021matrix}, in particular for obtaining tractable models for understanding low-temperature properties of various quantum phases of matter.
These include paradigmatic models such as the Heisenberg ferromagnet, the AKLT chain \cite{aklt1987rigorous,Affleck1988Sep}, Kitaev's toric code \cite{kitaev2003fault}, and parent Hamiltonians of matrix product and tensor network states \cite{Fannes1992Mar,perezgarcia2007matrix,cirac2021matrix,Wang2026Oct}.
Frustration-freeness combined with locality of the Hamiltonian can be used to also constrain the structure of low-energy excitations on top of the ground states: it underlies finite-size criteria for the existence of a spectral gap \cite{Knabe1988Aug,Nachtergaele1996Feb,Gosset2016Sep,Lemm2019May,Lemm2025Aug}, and it strongly constrains gapless excitations, which generically have quadratic or softer dispersion~\cite{Gosset2016Sep, Masaoka2024Nov,Masaoka2025Dec}.
Characterizing the frustration-free ground state space of a given local Hamiltonian is however not an easy task in general.
Deciding whether a Hamiltonian is frustration-free is known as the quantum satisfiability problem QSAT \cite{Bravyi2006Feb,Laumann2010Jun,Sattath2016Jun}, and frustration-freeness of specific models can even be unprovable~\cite{Shiraishi2026Nov}.
Complete characterizations of the ground state space are available only in restricted settings, such as two-body spin-$\frac{1}{2}$ Hamiltonians~\cite{deBeaudrap2010Aug,Ji2011Oct}, translation-invariant spin-$\frac{1}{2}$ chains~\cite{Bravyi2015Jun}, and qudit chains with generic interactions \cite{movassagh2010unfrustrated}, while already for spin-$1$ chains frustration-free models can possess unusual properties such as gapless ground states that violate the area law of entanglement~\cite{Bravyi2012Nov,Movassagh2016Nov}.
Frustration-free Hamiltonians also play an important role in the study of many-body dynamics, where the late-time dynamics can be understood in terms of low-energy physics of frustration-free Hamiltonians.
This is well-known in the context of Markov processes, where the Markov generator can often be equivalently expressed as a frustration-free Hamiltonian, and its steady state and slow modes correspond to the ground state and low-energy excitations of the Hamiltonian respectively~\cite{castelnovo2005rk}.
More recently, it has also been shown that in random circuits and Brownian models~\cite{lashkari2013towards, sunderhauf2019quantum, Agarwal_2022, Zhou2019May, xu2019locality, bauer2017stochastic, 10.21468/SciPostPhys.15.4.175, vardhan_entanglement_2024}, noise-averaged physical quantities reduce to matrix elements of an imaginary-time evolution generated by an effective Hamiltonian acting on $2k$ copies of the Hilbert space~\cite{lashkari2013towards, bauer2017stochastic, sunderhauf2019quantum, hunterjones2019unitary,  xu2019locality, McCulloch_2023, ogunnaike2023unifying, moudgalya2024, vardhan_entanglement_2024, hearth2025unitary}.
These effective Hamiltonians are frustration-free, and their ground state space can be mapped onto the $k$-commutant of the ensemble, i.e., the algebra of operators commuting with $k$ identical replicas of the evolution~\cite{AmbainisEmerson2007, HarrowLow2009, Gross2007Designs, Dankert2009, brandaoharrowhorodecki2016,moudgalya2022, moudgalya2022from, moudgalya2022exhaustive, moudgalya2023numerical, moudgalya2024, lastres2026}.
For instance, the $k=1$ effective Hamiltonian of $U(1)$-symmetric random circuits has the ground state structure of the Heisenberg ferromagnet, whose spin-wave excitations give rise to diffusive hydrodynamics of charged operators~\cite{ogunnaike2023unifying, hearth2025unitary, moudgalya2024}.
However, rigorously characterizing the $k$-commutant of a given set of unitaries is again a hard problem in general: while verifying that a given operator belongs to it is straightforward, proving that a given family of operators exhausts it for every system size is not.
In recent works~\cite{lastres2026geometryfreefermioncommutants,Lastres2026Aug}, we showed that for free-fermion systems, as well as for interacting systems forming symmetric $k$-designs~\cite{AmbainisEmerson2007, brandaoharrowhorodecki2016, hunterjones2019unitary} (i.e., whose commutant is the same as for the corresponding symmetric Haar ensemble), their effective Hamiltonians are not only frustration-free but also always \textit{ferromagnetic}, in the precise sense that their ground states are spanned by a set of product states that have the same configuration throughout the system, that we will refer to here as \textit{uniform product states}.
This leads to a simple geometric description of the $k$-commutant in terms of a \textit{commutant manifold}, a complex projective variety that parametrizes these uniform product states, and whose geometry we showed to be directly relevant for the dynamics of random circuits.
These manifolds generalize the coherent-state manifolds that arise in for example the field-theoretic descriptions of spin systems, such as the Heisenberg ferromagnet, whose ground states are uniform products of spin-coherent states, and they span the complete space of permutationally invariant states~\cite{Mele2024introductiontohaar}.
Numerous generalizations of such coherent state manifolds go under the name of generalized coherent states, which are states constructed from smooth homogeneous manifolds~\cite{generalized-coher-st}.
In this work we develop a general framework to characterize the part of the ground state space of a given Hamiltonian that is symmetric under permutation of the sites, provide a criterion for when they are completely spanned by uniform product states, and to determine the projective variety that parametrizes such product states.
The key observation is that, at every system size $L$, the permutation symmetric ground state space is dual to the degree-$L$ component of a single polynomial ideal $\mf h$, which is determined by the local terms of the Hamiltonian alone.
The condition that this space is spanned by uniform product states, a condition we will refer to as ferromagnetism in analogy to the Heisenberg ferromagnet, is then equivalent to the radicality of this ideal $\mf h$.
The ground state manifold is then the vanishing projective variety of the ideal $\mf h$, and the ground state degeneracy at every system size is given by its Hilbert function.
All these quantities can be computed with standard computer algebra tools \cite{Eisenbud,sagemath}, and the framework equally applies to non-ferromagnetic models, including those that only become ferromagnetic at large system sizes.
In contrast with the general frustration-free ground state problem \cite{Shiraishi2026Nov}, the restriction to permutation-symmetric ground states therefore enables the derivation of explicit and powerful criteria through a direct dictionary between ground state physics and algebraic geometry.
We further show how, for any on-site symmetry, our criterion can be used to prove that a given ensemble forms a symmetric $k$-design~\cite{hearth2025unitary}, a question of recent interest~\cite{mitsuhashi2025unitary, liu2024unitary}.
In some cases, we can also use it to obtain the $k$-commutant manifolds for ensembles that do not form $k$-designs, such as matchgate or Clifford circuits, where the geometry of such manifolds helps in computing averages over Gaussian states~\cite{lastres2026geometryfreefermioncommutants} and in studying the dynamics of observables~\cite{Lastres2026Aug}.
Altogether, our criteria reduce the characterization of a large class of $k$-commutants of locally generated unitary ensembles to a finite algebraic computation on the local gate set.
The remainder of this paper is organized as follows.
In Sec.~\ref{sec:main} we introduce the problem, provide the necessary algebraic definitions, and state the two main results of this work, Theorems~\ref{th:1} and~\ref{th:2}, which provide a complete characterization of ferromagnetic Hamiltonians and of their ground state manifolds.
We then show how to use these results to study the degenerate ground state space of frustration-free Hamiltonians, with several concrete examples.
In Sec.~\ref{sec:commutant} we show how these techniques can be applied to the problem of characterizing the $k$-commutant of the unitary ensemble generated by a given gate set, including proofs of several manifolds described in our recent work Ref.~\cite{Lastres2026Aug}.
In Sec.~\ref{sec:algebra} we finally provide a complete proof of our main results, including an overview of the necessary algebraic tools used.
We conclude in Sec.~\ref{sec:conclusion} with a discussion of open questions.

\section{Ferromagnetic Ground State Manifolds as Projective Varieties} % MARK: 2. ALGEBRA
\label{sec:main}
In this section we introduce an algebraic framework for proving that a given local frustration-free Hamiltonian on a many-body Hilbert space has a ground state space spanned by uniform product states, and for characterizing the set parametrizing such ground states, i.e., its ground state manifold.
For the simplicity of notation, we explicitly only do this for nearest-neighbor Hamiltonians, but all these results can be generalized straightforwardly to longer finite-ranged Hamiltonians.
\subsection{Main Definitions}
In this work we consider a Hamiltonian acting on a system of qudits $\mc H_L=(\mb C^d)^{\ot L}$:
\begin{equation}\label{eq:ffham}
	H=\sum_{\langle ij\rangle} h_{ij},\quad h \geq 0
\end{equation}
where $\langle ij\rangle$ indicates neighboring sites, and all $h_{ij}$ are equal to a given Hermitian positive-semidefinite matrix $h$ which acts on a pair of qudits $(\mb C^d)^{\ot 2}\cong\mc H_2$.
We assume that for all $L$, the set of nearest-neighbor bonds $\langle ij\rangle$ forms a connected graph.
Our methods can be easily extended to Hamiltonian systems with longer range terms, but for notational simplicity, in this work we will only discuss the nearest-neighbor case.

\begin{definition}[Uniform product state]\label{def:uni-prod}
A uniform product state is a state $\ket{\psi}\in\mc H_L$ of the form $\ket{\psi}=\ket{v}^{\ot L}$ where $\ket{v}\in\mb C^d$ is a state on a single site.
We will also often refer to this as a ferromagnetic state.
\end{definition}

\begin{definition}[Ground state space]\label{def:gssp}
Given $H$ as defined in Eq.~\eqref{eq:ffham}, its ground state space $\mc K_L$ is the set of vectors $\ket{\psi}\in \mc H_L$ such that $H\ket\psi= 0$, i.e., $\ket{\psi} \in \mrm{ker}(H)$ (well-defined only for $L\geq 2$).
Due to the positivity property of the terms $h_{ij}$, the ground state space is frustration-free, i.e., its elements are simultaneously ground states of every $h_{ij}$
\begin{equation}
	\mc K_L \defeq  \bigcap_{\langle ij\rangle} \mrm{ker}(h_{ij}).\label{eq:kerspace}
\end{equation}
\end{definition}

\begin{definition}[Ferromagnetic Hamiltonian]\label{def:ferro}
A Hamiltonian $H$ as defined in Eq.~\eqref{eq:ffham}, is said to be ferromagnetic if for some subset $X\subseteq \mb C^d$, the frustration-free ground state space [Eq.~\eqref{eq:kerspace}] is spanned by uniform product states parametrized by $X$
\begin{equation}
	\mc K_L = \mrm{span}\{\ket{v}^{\ot L},\ \ket{v}\in X\}.
	\label{eq:mynicecondition}
\end{equation}
\end{definition}
\noindent
Note that here by ``ferromagnetic'' we are not necessarily implying spontaneous symmetry breaking or a ferromagnetically ordered phase, but rather that the ground states are spanned by product states aligned in the same direction, similar to the spin-$\frac{1}{2}$ Heisenberg ferromagnet (see the example in Sec.~\ref{sec:applications}).
Nevertheless, in many cases when there are multiple degenerate ground states, there can also be an interpretation in terms of spontaneous symmetry breaking~\cite{moudgalya2024, ogunnaike2023unifying, hu2023spontaneous, Lessa2025Mar, ziereis2025swssb}, but we will not discuss that in this work.
\begin{definition}[Ground state manifold]\label{def:gsman}
Given $H$ as defined in Eq.~\eqref{eq:ffham}, its ground state manifold is the projectivization of the set of all vectors $\ket v$ such that $\forall L\geq 2: \ket{v}^{\ot L}\in\mc K_L$. This can be defined locally as:
\begin{equation}
	M_\mrm{GS} \defeq  \mb P\{\ket v\in \mb C^{d}:\ h(\ket v\ot\ket v)=0\}\subseteq \mb{CP}^{d-1},
	\label{eq:gsmanifold}
\end{equation}
where $\mb P\{\cdot\}$ is the projectivization operation where vectors are identified up to a scalar multiple $\forall \lambda\in\mb C^*:\ket v\sim\lambda\ket v$, and $\mb{CP}^{n}=\mb P(\mb C^{n+1})$ is the $n$-dimensional complex projective space.
\end{definition}
\noindent
Note that Eq.~\eqref{eq:gsmanifold} can also be used to define the  ground state manifold of models that are not completely ferromagnetic. 
In this case, $M_\mrm{GS}$ only characterizes the part of the ground state space $\mc K_L$ spanned by uniform product states, and the Hamiltonian might have additional ground states.
For completely ferromagnetic models, $M_\mrm{GS}$ is the projectivization of the largest $X$ that satisfies Eq.~\eqref{eq:mynicecondition}.
A simple consequence of these definitions is that the dimension of the ground state space of ferromagnetic Hamiltonians can at most grow polynomially with system size:
\begin{remark}
Since for any $\ket v\in\mb C^d$, the state $\ket v^{\ot L}$ lies within the vector space of permutation-invariant states $\mrm{Sym}^{L}(\mb C^d)$, whose dimension can be combinatorially shown to be $\binom{d+L-1}{d-1}$, the dimension of the ground state space of a ferromagnetic Hamiltonian can at most grow as $\mc O(L^{d-1})$ with system size.
\end{remark}

\begin{table*}[ht]
  \centering
  \renewcommand{\arraystretch}{1.3}
  \begin{tabular}{c l}
    \toprule
    \textbf{Symbol} & \multicolumn{1}{c}{\textbf{Definition}} \\
    \midrule
    $\mc K_L$ &
      The frustration-free ground state space of $H$ on $L$ sites (Definition~\ref{def:gssp}). \\
    $M_\mrm{GS}$ & The ground state manifold of $H$ (Definition~\ref{def:gsman})\\
    $\mf h$ & The polynomial ideal associated to the Hamiltonian $H$ [Theorem~\ref{th:1} and Eq.~\eqref{eq:simple-system-poly}].\\
    \midrule
    $S^d$ & The ring of all polynomials $P$ of $d$ complex variables (Definition~\ref{def:ideal}). \\
    $\mf a_L$ & The degree-$L$ component of the polynomial ideal $\mf a$ (Definition~\ref{def:ideal}).\\
    $V(\mf a)$ & The vanishing variety in $\mb{CP}^{d-1}$ of the homogeneous ideal $\mf a\subseteq S^d$ (Definition~\ref{def:vanishing}).\\
    $I(X)$ & The vanishing ideal in $S^d$ of the projective variety $X\subseteq \mb{CP}^{d-1}$ (Definition~\ref{def:radical}).\\
    \midrule
    $[x_1:\cdots:x_d]$ & Projectivization of the vector $(x_1,\cdots,x_d)\in \mb C^d$ in $\mb{CP}^{d-1}$ (see Definition~\ref{def:radical}).\\
    \bottomrule
  \end{tabular}
  \caption{Table of symbols. We only write the definitions of vanishing variety and vanishing ideal for the homogeneous case, since in this work we will only need to consider homogeneous ideals and projective varieties.}
  \label{tab:definitions}
\end{table*}

\subsection{Algebraic Preliminaries}
If in Eq.~\eqref{eq:gsmanifold} we parametrize $\ket v$ using $d$ complex variables $\{v_1,...,v_d\}$ in an orthonormal basis,
\begin{equation}
    \ket{v} = v_1\ket{1}+\dots +v_d \ket{d},
\end{equation}
then each component of the $d^2$-dimensional vector $h(\ket v\ot\ket v)$ is a homogeneous quadratic polynomial in these variables. 
Eq.~(\ref{eq:gsmanifold}) is then a system of polynomial equations, which defines $M_\mrm{GS}$ as a complex projective algebraic variety\footnote{Algebraic varieties might not be manifolds in the strict sense, as they can have singular points.} in $\mb{CP}^{d-1}$
\begin{equation}\label{eq:simple-system-poly}
    0= h(\ket v\ot\ket v) = \begin{pmatrix}
        P_1(v_1,...,v_d)\\
        \vdots\\
        P_{d^2}(v_1,...,v_d)
    \end{pmatrix}.
\end{equation}
In order to study these systems of polynomial equations, we now introduce some standard concepts from algebraic geometry, which will be useful in the statement of the main results. We refer the reader to textbooks on the subject for further technical details~\cite{Eisenbud}.

\begin{definition}[Polynomial ideal]\label{def:ideal}
Let $S^d$ be the ring of polynomials with complex coefficients in $d$ variables. 
An ideal is a vector space $\mf a\subseteq S^d$ such that
\begin{equation}
    \forall P\in S^d:\quad P\cdot \mf a \subseteq \mf a.
\end{equation}
Given a set of polynomials $\{P_\ell\}$, the ideal generated by them is the smallest ideal that contains them, it is denoted as $\langle\{P_\ell\}\rangle$, and it is equal to $\langle\{P_\ell\}\rangle=\{\sum_\ell Q_\ell P_\ell,\ Q_\ell\in S^d\}$. 
An ideal is said to be homogeneous if it is generated by homogeneous polynomials; in this case $\mf a$ is the direct sum of all degree-$L$ components $\mf a_L \defeq \mf a\cap S_L^d$, where $S_L^d\subset S^d$ is the set of homogeneous degree-$L$ polynomials. 
\end{definition}
\noindent
Ideals are natural objects to consider when studying systems of polynomial equations such as Eq.~\eqref{eq:simple-system-poly}, since if $x\in\mb C^d$ is a solution to the system of equations, then $\forall P\in \langle\{P_\ell\}\rangle: P(x)=0$ (and vice versa).
The set of all solutions to a system of polynomial equations is hence encoded in the notion of \textit{vanishing variety} of an ideal.
\begin{definition}[Vanishing variety]\label{def:vanishing}
Given an ideal $\mf a\subseteq S^d$, its vanishing variety $V(\mf a)$ is the set of points in $\mb C^d$ such that $P(x_1,...,x_d)=0$ for every $P\in \mf a$. This condition only needs to be checked on a set of generators for the ideal. 
If the ideal $\mf a$ is homogeneous, one can define the (projective) vanishing variety as a subset of $\mb{CP}^{d-1}$, since homogeneous polynomials of degree $D$ satisfy $P(\lambda x_1,...,\lambda x_d)=\lambda^D P(x_1,...,x_d)$. 
\end{definition}
\noindent Note however that different ideals may define the same vanishing variety.
For example in $S^2$ --- i.e., the set of polynomials in two variables $P(x,y)$ --- the ideals $\langle x\rangle$ and $\langle x^2\rangle$ are respectively the sets of all polynomials whose terms are all at least linear or quadratic in $x$. 
Both ideals are homogeneous, and their vanishing variety is given by the points $(0,y)\in\mb C^2$.
Equivalently, this is the unique point $[0\!:\!1]\in\mb{CP}^1$, where $[x:y]$ indicates the equivalence class of all $(\lambda x,\lambda y)$ points. 
It is however possible to associate a unique largest ideal that vanishes on any given algebraic variety, and such an ideal is said to be \textit{radical}.
\begin{definition}[Radical ideal and vanishing ideal]\label{def:radical}
An ideal $\mf a\subseteq S^d$ is defined to be radical if there are no $P\in S^d$ such that $P\notin \mf a$ but $P^2\in \mf a$.
The \textit{radical} $\sqrt{\mf a}$ of an ideal $\mf a$ is the smallest radical ideal that contains $\mf a$.
Given an algebraic variety $X$, its vanishing ideal $I(X)$ is defined as the largest ideal that vanishes on $X$.
If $X$ is a projective set, then $I(X)$ is the set of all polynomials that vanish on $(\lambda x_1,...,\lambda x_d)$ for any point $[x_1\!:...:\!x_d]\in X$.
\end{definition}
\noindent 
In the example above, the ideal $\langle x\rangle$ is radical, while $\langle x^2\rangle$ is not since $x\notin \langle x^2\rangle$ while $x^2\in \langle x^2\rangle$.
As we showed above they have the same vanishing variety $\{[0:1]\}\subseteq\mb{CP}^1$.

\begin{remark}[Nullstellensatz~\cite{Eisenbud}]\label{remark:null}
This important result in algebraic geometry states that a polynomial ideal $\mf a$ over the complex field, whose vanishing variety is $X =V(\mf a)$, is radical if and only if it is the vanishing ideal $I(X)$ of $X$.
This also implies that for any ideal $\mf a$ with a vanishing variety $X$, its radical is the vanishing ideal of $X$, i.e., $\sqrt{\mf a}=I(X)$.
In other words, every variety is uniquely associated to a radical ideal and vice versa.
\end{remark}
\noindent In the same example above, since $\langle x\rangle$ is radical, we have from the Nullstellensatz that $I(\{[0:1]\})=\langle x\rangle$.
%s
\subsection{Main Results}
The two main results that we present in this section are in the following theorems.
The first provides a general and complete characterization of ferromagnetic Hamiltonians and their ground state manifold in terms of local algebraic data, which can be computed directly from the local Hamiltonian term $h$ of Eq.~\eqref{eq:ffham}.
\begin{theorem}\label{th:1}
Let $H$ be a Hamiltonian as in Eq.~\eqref{eq:ffham} and suppose its two-site ground state space is symmetric, i.e.,
\begin{equation}
	\mc K_2 = \mrm{ker}(h) \subseteq \mrm{Sym}^2(\mb C^d), \label{eq:gssym}
\end{equation}
where $\mrm{Sym}^2(\cdot)$ indicates the second symmetric tensor power,  and suppose there does not exist a strict subspace $W \subset \mathbb{C}^d$ such that $\mathcal{K}_2 \subseteq \mrm{Sym}^2(W)$.
Let $\mf h$ be the polynomial ideal generated by the homogeneous quadratics $h(\ket v\ot\ket v)$ [as explained in Eq.~\eqref{eq:simple-system-poly}], whose vanishing variety is $V(\mf h)=M_\mrm{GS}$, defined in Eq.~\eqref{eq:gsmanifold}.
Then, we have that
\begin{center}
    $H$ is ferromagnetic (Definition~\ref{def:ferro}) if and only if $\mf h$ is a radical ideal (Definition~\ref{def:radical}).
\end{center}
\end{theorem}
\noindent 
We defer the proof of this Theorem to Sec.~\ref{subsec:th1proof}.
For any given $h$, these conditions can all be checked using Computer Algebra System (CAS) software, and some example codes are provided in Ref.~\cite{zenodoalgebranotebooks} and discussed in Sec.~\ref{sec:applications} and~\ref{sec:commutant}.
\begin{remark}\label{remark:th1}
If there is a subspace $W\subset\mb C^d$ such that $\mc K_2\subseteq \mrm{Sym}^2(W)$, and $W$ is the smallest such space, then the theorem can be applied on this subspace directly by faithfully reducing the local Hilbert space $h\mapsto \Pi_W h \Pi_W$, where $\Pi_W$ is the projector onto $W$. This condition is therefore not restrictive, and can be assumed without loss of generality. 
In such a case, if $H$ is ferromagnetic, then $\mrm{span}(M_\mrm{GS})=W$.
\end{remark}
\noindent As an additional result, in Sec.~\ref{sec:dimension-gs} we show how to compute the dimension $\mrm{dim}(\mc K_L)$ of the ground state space of Hamiltonians with a symmetric ground state space, i.e., satisfying Eq.~\eqref{eq:gssym}.
If $H$ is ferromagnetic, this is related to a numerical invariant of the ground state manifold $M_\mrm{GS}$ that we discuss below.
The second main result geometrically characterizes the ground state manifold $M_\mrm{GS}$ for ferromagnetic Hamiltonians.
\begin{theorem}\label{th:2}
Let $H$ be a ferromagnetic Hamiltonian (Definition~\ref{def:ferro}) and $X\subseteq\mb C^d\setminus\{0\}$ be a nonempty set of vectors.
Let $I_\mrm{hom}(X)$ be the ideal generated by all homogeneous polynomials that vanish on $X$.
Then $\mc K_L=\mrm{span}\{\ket v^{\ot L}:\ \ket v\in X\}$ for all $L$ if and only if the ground state manifold $M_\mrm{GS}$ is the projective variety on which the ideal $I_\mrm{hom}(X)$ vanishes (this might be larger than $\mb P(X)$ itself).
Equivalently, $M_\mrm{GS}$ is the Zariski closure of $\mb P(X)$ in $\mb{CP}^{d-1}$~\cite{Eisenbud}.
\end{theorem}
\noindent
We defer the proof of this Theorem to Sec.~\ref{subsec:th2proof}.
As we discuss in Sec.~\ref{sec:commutant}, this has direct implications for the study of $k$-commutants and symmetric unitary designs, relating to the $k$-commutant manifolds we study in Ref.~\cite{Lastres2026Aug}.
\subsection{Computing the dimension of a symmetric ground state space}\label{sec:dimension-gs} % MARK: *dimension
Given a Hamiltonian $H$ as in Eq.~\eqref{eq:ffham} which satisfies the symmetric ground state condition Eq.~\eqref{eq:gssym}, let $\mf h$ be the associated polynomial ideal defined in the statement of Theorem~\ref{th:1}.
We will now provide a method for computing the dimension of its ground state space, regardless of whether $H$ is ferromagnetic or not.
From Lemma~\ref{lem:horth} that we will discuss in Sec.~\ref{subsec:th1proof}, it follows that
\begin{equation}
    \mc D(L)\defeq\mrm{dim}(\mc K_L)=\mrm{dim}(S^d_L)-\mrm{dim}(\mf h_L).
\end{equation}
It turns out that $\mc D(L)$ is an important algebraic invariant of the ideal $\mf h$, known as the Hilbert function of the quotient ring $S^d/\mf h$~\cite{Eisenbud}.
Its generating function is the Hilbert series, which is in general a rational function, and it has the form:
\begin{equation}
	\mrm{HS}(t)\defeq \sum_{L=0}^\infty \mc D(L)\, t^L=\frac{N(t)}{(1-t)^{\delta}},
\end{equation}
where $N(t)$ is some polynomial and $\delta=\mrm{dim}_{\mb C}(M_\mrm{GS})+1$ [recall that $M_\mrm{GS}\defeq V(\mf h)$ even if $H$ is not ferromagnetic].
Since radical ideals are in one-to-one correspondence with algebraic varieties embedded in $\mb{CP}^{d-1}$, for ferromagnetic Hamiltonians $\mc D(L)$ can be seen as a numerical invariant of the ground state manifold $M_\mrm{GS}$ itself.
It is also known that for any ideal $\mf h$, there exists some $L_0\in\mb N$ such that for all $L\geq L_0$, the Hilbert function $\mc D(L)$ is equal to a polynomial of degree $\delta-1$, known as the Hilbert polynomial $\mrm{HP}(L)$.
This remarkable fact about the regularity of $\mc D(L)$ allows us to introduce a weaker version of the ferromagnetic condition of Definition~\ref{def:ferro}, where ferromagneticity only holds for large system sizes.
This is of more physical relevance for many-body quantum systems, where phenomena appearing only at system sizes $L<L_0$ are often disregarded as finite-size effects.
We provide concrete examples in Sec.~\ref{subsubsec:nonex}.
\begin{definition}[Eventually ferromagnetic Hamiltonian]\label{def:asy-ferro}
A Hamiltonian $H$ as defined in Eq.~\eqref{eq:ffham}, is said to be eventually ferromagnetic if for some $L_0\in\mb N$ it satisfies the ferromagnetic condition Eq.~\eqref{eq:mynicecondition} for all $L\geq L_0$. Theorem~\ref{th:1} implies that $H$ satisfying symmetric ground state condition Eq.~\eqref{eq:gssym} is eventually ferromagnetic if and only if the Hilbert polynomial of the ideal $\mf h$ is equal to the Hilbert polynomial of its radical $\sqrt{\mf h}$.
\end{definition}
\noindent If a Hamiltonian is not eventually ferromagnetic, then its ground state space will eventually be strictly larger than the one spanned by its ground state manifold, and the difference in dimensions will be given by the difference of the two Hilbert polynomials for $\mf h$ and $\sqrt{\mf h}$.
On the other hand, for an eventually ferromagnetic Hamiltonian, the ground state dimensions $\mathcal{D}(L)$ need not match the Hilbert polynomial $\text{HP}(L)$ for $L < L_0$, but it will for all $L \geq L_0$.
Given a set of polynomial generators for an ideal, the exact forms of the Hilbert series and of the Hilbert polynomial can be computed using CAS software, making these computations easy to perform.
We demonstrate this in the examples of Sec.~\ref{sec:applications} and~\ref{sec:commutant}~\cite{zenodoalgebranotebooks}.
\subsection{Numerical Methods, Applications, and Examples} % MARK: * applications
\label{sec:applications}
We now describe the general procedure for verifying that a Hamiltonian $H$ [as in Eq.~\eqref{eq:ffham}] is ferromagnetic, and to then obtain its ground state manifold.
While we discuss this for the case of nearest-neighbor Hamiltonians, this method can be straightforwardly generalized to Hamiltonians with multi-site terms.
The procedure is the following:
\begin{enumerate}[i.]
    \item Compute the ground states $\{\ket{\Psi_i}\}$ of $h$ on two sites, and verify that they are symmetric under swapping of the sites.
    This condition is necessary to apply Theorem~\ref{th:1}, and we will not make any statement about the properties of the Hamiltonian if it is not satisfied.
    Such a Hamiltonian breaks the ferromagnetic condition [Eq.~\eqref{eq:mynicecondition}] at $L=2$, but could nonetheless be eventually ferromagnetic as in Definition~\ref{def:asy-ferro} if $\mc K_L\subseteq\mrm{Sym}^L(\mb C^d)$ for $L\geq L_0$.
    \item If the restriction to a single site of the 2-site ground state projector $\tr_\mrm{(site\, 2)}(\sum_i\ketbra{\Psi_i}{\Psi_i})$ is not full rank, restrict the one-site Hilbert space to its support (as explained in Remark~\ref{remark:th1}).
    \item Parametrize vectors in the one-site Hilbert space as $\ket v=\sum_{n=1}^d v_n\ket n$, with $\ket{n}$ being the computational basis, where $d$ is the size of the reduced on-site Hilbert space if a restriction has been performed in the previous step.
    \item Apply Definition~\ref{def:gsman} [see also Eq.~\eqref{eq:simple-system-poly}] to find the polynomials that characterize $M_\mrm{GS}$, and construct their polynomial ideal $\mf h\subseteq S^d$: Theorem~\ref{th:1} states that $H$ is ferromagnetic if and only if $\mf h$ is radical.
    \item If $H$ is ferromagnetic then $M_\mrm{GS}$ completely characterizes the ground state space $\mc K_L$ of $H$ through Eq.~\eqref{eq:mynicecondition}, and its dimension can be computed using standard CAS software, via the invariants described in Sec.~\ref{sec:dimension-gs}.
    If $H$ is not ferromagnetic, then it will possess more ground states than those parametrized by $M_\mrm{GS}$, but the techniques of Sec.~\ref{sec:dimension-gs} will still apply for computing the dimension of $\mc K_L$.
\end{enumerate}
All these steps can be automated on a computer. Since all the steps only depend on a single local Hamiltonian term $h$, the dimension of the vectors and systems of equations under consideration scales as $d^2$, while the number of variables scales as $d$. We now show several examples of applications of Theorems~\ref{th:1} and~\ref{th:2}, including proofs of several statements from Ref.~\cite{Lastres2026Aug}. All the necessary numerical checks are collected in Jupyter notebooks in Ref.~\cite{zenodoalgebranotebooks}.

\subsubsection{Ground state manifolds for simple ferromagnetic models}

\paragraph*{Heisenberg XXX model.} 
One of the simplest examples of ferromagnetic Hamiltonian, as in Definition~\ref{def:ferro}, is given by the Heisenberg ferromagnet, where $d=2$ (i.e., $\mc H_1=\mb C^2$), and
\begin{equation}\label{eq:heis-int}
    H_\mrm{XXX}=\frac{1}{2}\sum_{\langle ij\rangle} \big(\1-X_iX_j-Y_iY_j-Z_iZ_j\big) = 2\sum_{\langle ij\rangle} \big(\Pi_{\Lambda^2\mb C^2}\big)_{ij}
\end{equation}
where $X,Y,Z$ are the Pauli matrices and $\Pi_{\Lambda^2\mb C^2}$ is the projector onto the subspace of antisymmetric states on two qubits.
By following the definition of $\mf h$ in Theorem~\ref{th:1} [cf. Eq.~\eqref{eq:simple-system-poly}], it is clear that in this case $\mf h$ is the zero ideal $\langle 0\rangle$, since the operator $\Pi_{\Lambda^2\mb C^2}$ kills every vector of the form $\ket{v}\ot\ket{v}$.
The ideal $\mf h$ is thus trivially radical, and by Theorem~\ref{th:1}, the Hamiltonian is ferromagnetic.
Since $\mf h=\langle 0\rangle$ imposes no constraint on the ground state manifold, 
\begin{equation}
    M_\mrm{GS}=V(\mf h)=\mb{P}\{\mb C^2\}=\mb{CP}^1\cong \mb S^2
\end{equation}
i.e., the ground state manifold is equal to the Bloch sphere parameterizing all spin-$\frac{1}{2}$ pure states.
The Hilbert polynomial for this ideal is $\mrm{HP}(L)=L+1$, which matches $\mrm{dim}(\mc K_L)$ for every system size $L$.
This recovers the well-known ground state manifold and degeneracy of the Heisenberg ferromagnet.
(Ref.~\cite[Notebook 1]{zenodoalgebranotebooks})

\paragraph*{The $es\eta$ toy model.}
Another simple model of interest is the $es\eta$ model that we introduced in Ref.~\cite{Lastres2026Aug} as a toy model for random circuit dynamics in the presence of continuous symmetries.
It is the simplest ferromagnetic model with a singular ground state manifold, and it is defined by
\begin{gather}
	h^{(es\eta)}_{ij}=h^{(es)}_{ij}+h^{(\eta s)}_{ij}+h^{(e\eta)}_{ij},\label{eq:esn-ham}\\
	h^{(\sigma s)}_{ij}=\ketbra{\sigma s}{\sigma s}+\ketbra{s\sigma}{s\sigma}-
	\ketbra{\sigma s}{s\sigma}-\ketbra{s\sigma}{\sigma s}\!,\\
	h^{(e\eta)}_{ij}=\Delta(\ketbra{\eta e}{\eta e}+\ketbra{e\eta}{e\eta})+
	\ketbra{\eta e}{e\eta}+\ketbra{e\eta}{\eta e}\!,\!
\end{gather}
where $\{\ket{e},\ket{s},\ket{\eta}\}$ is an orthonormal basis of $\mb C^3$, $\sigma\in\{e,\eta\}$, and $\Delta>1$.
Note that $h^{(\sigma s)}_{ij}$ is exactly the two-site Heisenberg XXX interaction of Eq.~\eqref{eq:heis-int}, while $h^{(e\eta)}_{ij}$ is a gapped interaction term between $\ket{e}$ and $\ket{\eta}$ states.
$h^{(es\eta)}_{ij}$ satisfies Eq.~\eqref{eq:gssym}, and if we parametrize local degrees of freedom as $\ket v=x_0\ket e+x_1\ket s+x_2\ket\eta$, we find that $\mf h$ is the radical ideal
\begin{equation}
    \mf h = \langle x_0x_2\rangle,
\end{equation}
which describes a ground state manifold $M_\mrm{GS}=V(\mf h)$ composed of two Bloch spheres---the ones parametrizing states of the form $x_0\ket e+x_1\ket s$ and $x_1\ket s+x_2\ket\eta$---which touch at the single point $[0:1:0]\in\mb{CP}^2$ associated to the state $\ket s$.
This corresponds to the fact that the ground states of the $es\eta$ model are spanned by the ground states of the two Heisenberg ferromagnets $h^{(es)}_{ij}$ and $h^{(\eta s)}_{ij}$.
The Hilbert polynomial for this ideal is $\mrm{HP}(L)=2L+1$, which matches $\mrm{dim}(\mc K_L)$ for every system size $L$.
(Ref.~\cite[Notebook 2]{zenodoalgebranotebooks})
\subsubsection{Magnons and non-radical ideals}\label{sec:magnons}
We now discuss an example beyond ferromagnets, where the ideal $\mf{h}$ fails to be radical.
Let us consider the Heisenberg ferromagnet of Eq.~\eqref{eq:heis-int} and add to it the interaction term
\begin{equation}
    H= H_\mrm{XXX}+\Delta \sum_{\langle ij\rangle} \ketbra{\up\up}{\up\up}_{ij}
\end{equation}
with $\Delta>0$.
We parametrize $\ket v=x_0\ket\up+x_1\ket\dn$.
For $L>1$ this Hamiltonian has exactly two ground states, the fully-polarized down state, and the ``W state'' with a single magnon of zero momentum on top of it:
\begin{equation}
    \ket D=\ket{\dn}^{\ot L},\quad\text{and}\quad \ket W=\frac{1}{\sqrt L}\sum_{i=1}^L\ket{\dots\dn\dn\up_i\dn\dn\dots}.
\end{equation}
The Hamiltonian is not ferromagnetic, and correspondingly $\mf h=\langle x_0^2\rangle$ is not radical.
The ground state manifold $V(\mf h)=\mb P\{\ket{\dn}\}$ only captures the fully-polarized ground state, which is the only uniform product state in $\mc K_L$.
However the ideal $\mf h$ does contain additional information; indeed its Hilbert polynomial is $\mathrm{HP}(L)=2$, which captures both ground states, as we know from Sec.~\ref{sec:dimension-gs}.
In the language of algebraic geometry~\cite{Eisenbud}, the ideal $\mf h=\langle x_0^2\rangle$ is often interpreted geometrically not just as a single point, but as a point \textit{with a one-dimensional tangent space} in the direction $\ket{\up}$.
This provides a suggestive interpretation of the magnon state as this tangent vector:
\begin{equation}\label{eq:tangent-def}
    \dv{\epsilon}\bigg|_{\epsilon=0}\big(\ket{\dn} + \epsilon\ket\up\big)^{\otimes L} \propto \ket W.
\end{equation}
This idea of interpreting the ground state space as a point plus a tangent vector is further strengthened by the fact that the local expectation value for energy around the ground state does not follow the usual quadratic scaling of low-energy excitations on top of a uniform product ground state, but rather scales quartically as $\bra{v\ot v}h\ket{v\ot v}\sim \Delta \epsilon^4$.
This is because in the low-energy expansion, the tangent deformations of Eq.~\eqref{eq:tangent-def}---which are usually responsible for the quadratic scaling---have zero energy, and the leading contribution is therefore found at higher order.
More generally, we could expect that for non-radical $\mathfrak h$ (i.e., non-ferromagnetic Hamiltonians) the ground state should be interpreted in terms of the \textit{scheme} defined by $\mathfrak h$~\cite{Eisenbud}, and not just by its vanishing variety $M_\mathrm{GS}$; however we leave a precise mathematical treatment of such cases for future work. (Ref.~\cite[Notebook 3]{zenodoalgebranotebooks})

\subsubsection{Eventually ferromagnetic Hamiltonians and finite-size effects}
\label{subsubsec:nonex}
We finally introduce a few examples in order to show that systems that satisfy the ferromagnetic condition Eq.~\eqref{eq:mynicecondition} up to a given system size $L_0$ need not be ferromagnetic for all $L$, and that vice versa systems may be non-ferromagnetic up to a finite system size $L_0$ and still verify the ferromagnetic condition for all larger system sizes.
The properties of the Hilbert polynomial introduced in Sec.~\ref{sec:dimension-gs} imply that there always exists a finite value of $L_0$ such that for all $L>L_0$ the ferromagnetic condition Eq.~\eqref{eq:mynicecondition} is either always satisfied or never satisfied.
\paragraph*{Ferromagnetic only at small system sizes.} 
Consider $d=4$ and the two-site interaction
\begin{equation}
        h = \Pi_{\Lambda^2\mb C^4} + \sum_{a=1}^{3}\ketbra{\chi_a}{\chi_a},\quad\text{where}\quad
    \begin{cases}
        \ket{\chi_1} = 2\ket{33}+\ket{14}+\ket{41},\\
        \ket{\chi_2} = 2\ket{11}+\ket{24}+\ket{42},\\
        \ket{\chi_3} = \ket{22}+\ket{33},
    \end{cases}
\end{equation}
where $\Pi_{\Lambda^2\mb C^4}$ is the projector onto the antisymmetric two-site subspace, so that Eq.~\eqref{eq:gssym} holds by construction.
Writing $\ket v = x\ket 1+y\ket 2+z\ket 3+w\ket 4$, the ideal $\mf h$ is
\begin{equation}\label{eq:non-example1}
	\mf h = \langle\, z^2+xw,\ x^2+yw,\ y^2+z^2\, \rangle\subseteq S^4.
\end{equation}
The ideal is \textit{not} radical, and the ground state manifold $V(\mf h)$ consists of the seven points $\ket{\psi_z}=-z^2\ket 1-z^4\ket 2+z\ket 3+\ket 4$ with $z=0$ or $z^6=-1$.
In the system of equations defining the manifold the root $z=0$ is double, and so, similarly to Sec.~\ref{sec:magnons}, the point $\mb P\{\ket{4}\}$ should be seen as having a one-dimensional tangent space in the direction $\ket 3$.
Concretely, this means that the following ``W state'' is a ground state for any $L$
\begin{equation}
    \ket{W}=\sum_{i=1}^{L}\ket{4\cdots 4\, 3_i\, 4\cdots 4}.
\end{equation}
For $L=2$ this state is a linear combination of the seven uniform product ground states, but for $L\geq 3$ it is not;
this is because $\mf h_2=(\sqrt{\mf h})_2$ but $\mf h_L\neq(\sqrt{\mf h})_L$ for $L\geq 3$.
At $L=3$ the additional polynomial $xyz+zw^2$ appears in $(\sqrt{\mf h})_3$, which is absent in $\mf h_3$; physically this would correspond to a $3$-site interaction that if added to the Hamiltonian would render the ground state ferromagnetic by gapping-out the $\ket{W}$ state.
(Ref.~\cite[Notebook 4]{zenodoalgebranotebooks})
\paragraph*{Eventually ferromagnetic.}
Consider $d=3$ and let $h$ be
\begin{equation}
    h = \Pi_{\Lambda^2\mb C^3} + \ketbra{12} + \ketbra{13} + \ketbra{22} + \ketbra{33},
\end{equation}
such that the two-site ground state is equal to $\mrm{span}\{\ket{11},\ket{23}+\ket{32}\}$; writing $\ket v=x\ket 1+y\ket 2+z\ket 3$, the ideal $\mf h$ is
\begin{equation}\label{eq:non-example2}
    \mf h=\langle\, xz,\ xy,\ y^2,\ z^2\,\rangle\subseteq S^3,
\end{equation}
whose radical is $\sqrt{\mf h}=\langle y,z\rangle$, corresponding to there being only one uniform product ground state, $\ket{1}^{\ot L}$.
For $L>2$ this is the only ground state, and so the model is eventually ferromagnetic according to Definition~\ref{def:asy-ferro}.
However, for $L=2$ one also finds the additional symmetric dimer state $\ket{23}+\ket{32}$ in the ground state space.
These facts can be verified by studying the Hilbert series and Hilbert polynomial of the ideal $\mf h$ (Ref.~\cite[Notebook 4]{zenodoalgebranotebooks}).
There are many more examples of eventual ferromagnets beyond this simplest one; a family of physically relevant ones appear in the study of commutant manifolds of symmetric systems that exhibit non-universality, and we discuss them in the next section.
\section{Commutant manifolds and relation to unitary $k$-designs} % MARK: 3. COMMUTANT
\label{sec:commutant}
We now discuss how this characterization can be utilized in proving that certain unitary gate sets form $k$-designs~\cite{Gross2007Designs, Dankert2009, HarrowLow2009, Mele2024introductiontohaar}.
Consider a many-body Hilbert space $\mc B_L = (\mb C^q)^{\ot L}$ and an ensemble of unitaries $\mc U$ acting on it that forms a group.
The \textit{$k$-commutant} of this ensemble $\mc U$ is the algebra of all operators acting on the $k$-fold replicated Hilbert space that commute with the $k$-th tensor power of all unitaries $U\in\mc U$, in formulas~\cite{Mele2024introductiontohaar,bittel2025clifford, liu2024unitary,lastres2026, lastres2026geometryfreefermioncommutants,Lastres2026Aug}:
\begin{equation}
	\com{\mc U}\! \defeq\! \{ Y\! \in \mathrm{End}(\mc B_L^{\ot k}) : [U^{\ot k}\!,Y] = 0, \;\forall\, U\!\in \mc U \}.\label{eq:comm}
\end{equation}
We say that a given unitary ensemble $\mc U$ forms a \textit{$k$-design}~\cite{Gross2007Designs, Dankert2009, HarrowLow2009, Mele2024introductiontohaar} if its $k$-th moments match with those of the Haar ensemble of all global unitaries acting on the Hilbert space.
If $\mc U$ is a compact group with its uniform probability measure, this can be shown to be equivalent to the condition that the $k$-commutant of the given unitary ensemble is equal to the $k$-commutant of that global Haar ensemble~\cite{Mele2024introductiontohaar}.
Similarly, a symmetric unitary ensemble $\mc U$ where each element $U\in\mc U$ commutes with a symmetry group $G$ is said to form a \textit{symmetric $k$-design}~\cite{lastres2026,Lastres2026Aug,liu2024unitary,Li2024Dec,hearth2025unitary,mitsuhashi2025unitary} if its $k$-commutant is equal to the $k$-commutant of the set of all global symmetric unitaries.

In many cases of interest, the unitary ensemble $\mc U$ will be the set of all unitaries obtained by composing local 2-site unitaries $u_{\alpha,ij}$ in a given local ensemble $\{u_{\alpha,ij}\}$.
If this local ensemble is furthermore generated by Hermitian interactions $\mc G=\{h_{\alpha,ij}\}$ acting on pairs of sites, then $\mc U$ is simply the exponential of the Lie algebra generated by the operators $\mc G$~\cite{d2007introduction}, i.e. the \textit{dynamical Lie algebra}:
\begin{equation}
	U=\exp(iH),\quad H\in \mf{Lie}(\mc G).
\end{equation}
Since the constraints imposed on $Y\in\com{\mc U}$ by Eq.~\eqref{eq:comm} are linear, the problem of characterizing the $k$-commutant can equivalently be expressed by thinking of (super)operators $Y\in \mathrm{End}(\mc B_L^{\ot k})$ as states ${\ket{Y}\in\mc B_L^{\ot 2k}}$ on twice the number of copies of the Hilbert space~\cite{moudgalya2024, lastres2026, lastres2026geometryfreefermioncommutants, Lastres2026Aug}.
For example, when $k=1$:
\begin{equation}
	Y = \sum_{\mu\nu} Y_{\mu\nu} \ket{\mu}\!\bra{\nu} \iff \ket Y = \sum_{\mu\nu} Y_{\mu\nu} \ket{\mu}\ket{\nu}.\label{eq:vectorization}
\end{equation}
For general $k$, we use the convention that odd copies of the Hilbert space correspond to `ket' states in $\mc B_L$, and even copies to `bra' states in the dual $\mc B_L^*$.
For a unitary operator $U$, in this representation we have
\begin{equation}
    [U^{\ot k},Y]=0 \iff (U \otimes U^\ast)^{\ot k}\ket Y=\ket Y,\label{eq:unitary-comm}
\end{equation}
so that $\com{\mc U}$ is the set of states $\ket{Y}\in\mc B_L^{\ot 2k}$ which are stabilized by $(U \otimes U^\ast)^{\ot k}$ for all $U\in\mc U$.
In this notation, $\mc U$ can be shown to be a symmetric $k$-design for a given symmetry group $G$ if and only if~\cite{liu2024unitary,Li2024Dec,hearth2025unitary,mitsuhashi2025unitary}
\begin{equation}\label{eq:design-commutant}
    \com{\mc U} = \mrm{span}\big\{\mc S_\sigma\ket{U_{g_1}\ot \dots \ot U_{g_k}}\!,\; g_1,\dots,g_k\in G,\;\sigma\in S_k\big\}
\end{equation}
where $U_g$ is the representation of $G$ on the many-body Hilbert space, $S_k$ is the permutation group on $k$ elements, and $\mc S_\sigma$ is the operator that applies the permutation $\sigma$ on the even (`bra') factors of the tensor product $\mc B_L^{\ot 2k}$.
\subsection{Commutants as ground states of frustration-free Hamiltonians}
For unitary ensembles generated by local gates $\{u_{\alpha,ij}\}$ through arbitrary composition of the gates, Eq.~\eqref{eq:unitary-comm} only needs to be checked on the local unitary generators in order to ensure that $Y$ is an element of the commutant.
In this case the problem of finding the $k$-commutant of $\mc U$ becomes a frustration-free ground state problem, as defined in Definition~\ref{def:gssp}.
Let $\mc U_{ij}$ be the unitary group generated by the local gates on a given pair of sites, we can then define the projector
\begin{equation}\label{eq:eff-ham-projj}
    \Pi_{ij}^{(k)}=\1 - \int_{\mc U_{ij}}\dd u\,(u\ot u^*)^{\ot k},
\end{equation}
where $\dd u$ is the Haar measure on $\mc U_{ij}$, and the integral is replaced by a sum if the gate set is discrete.
Then
\begin{equation}
    Y\in\com{\mc U}\iff \forall\langle ij\rangle:\Pi_{ij}^{(k)}\ket Y=0.
\end{equation}
Hence if we define the effective Hamiltonian $H^{(k)} = \sum_{\langle ij\rangle} \Pi_{ij}^{(k)}$,
\begin{equation}
    \com{\mc U} = \mrm{ker}(H^{(k)}) =  \bigcap_{\langle ij\rangle}\mrm{ker}(\Pi_{ij}^{(k)}).
\end{equation}
This positive-semidefinite Hamiltonian acts locally on the replica Hilbert space $\mc H_L=((\mb C^q)^{\ot 2k})^{\ot L} =\mc B_L^{\ot 2k}$, where each site is copied $2k$ times such that $d=q^{2k}$.
In the case of continuous gate sets generated by local Hamiltonian terms, it is also possible to construct an effective Hamiltonian with analogous properties without the need to perform a Haar integral~\cite{moudgalya2024}.
Given a set of local generators $\mc G=\{h_{\alpha,ij}\}$, we define an effective Hamiltonian with $\com{\mc U}$ as its ground state space as follows
\begin{gather}\label{eq:super-ham}
	\tilde H^{(k)}=\sum_{\langle ij\rangle}\left[\sum_\alpha \left(\mc L_{\alpha,ij}^{(k)}\right)^2\right],\qquad\mc L^{(k)}_{\alpha,ij}\!\defeq\!\sum_{l=1}^k\1^{\ot 2(l-1)}\ot(h_{\alpha,ij}\ot\1-\1\ot h_{\alpha,ij}^*)\ot\1^{\ot 2(k-l)},
\end{gather}
where the operators $\mc L_{\alpha,ij}^{(k)}$ are such that $\mrm{exp}(i\theta \mc L_{\alpha,ij}^{(k)})=(u\ot u^*)^{\ot k}$ for $u=\mrm{exp}(i\theta h_{\alpha,ij})$.
Such effective Hamiltonians, sometimes referred to as super-Hamiltonians in the literature, naturally appear in the  study of Brownian circuit models~\cite{enriched-phases,swann2025,fava2024, Zhang2022universal, moudgalya2024, vardhan_entanglement_2024, lastres2026, PhysRevX.15.021020, swann2026continuummechanicsentanglementnoisy, Bernard_2021, 10.21468/SciPostPhys.15.4.175,lastres2026geometryfreefermioncommutants,Lastres2026Aug}.

We now apply the criteria of Sec.~\ref{sec:main} to various unitary ensembles generated by local gates, which allows us to determine their $k$-commutants and whether they form symmetric $k$-designs with respect to their on-site symmetry group $G$ for all system sizes.
We start with a key observation that we also used in Ref.~\cite{Lastres2026Aug}.
\begin{remark}[Ferromagnets and $k$-designs~\cite{Lastres2026Aug}]
    An ensemble $\mc U$ with an on-site symmetry group $G$ acting as $U_g=u_g^{\ot L}$, can only form a symmetric $k$-design if the corresponding effective Hamiltonian is ferromagnetic, since the $k$-commutant of Eq.~(\ref{eq:design-commutant}) is---in its vectorized form---spanned by uniform product states.
\end{remark}
We will use Theorem~\ref{th:1} in order to determine whether the effective Hamiltonians are ferromagnetic.
If that is the case, we also characterize their ground state manifolds, which in this setting are also known as \textit{commutant manifolds}~\cite{lastres2026geometryfreefermioncommutants, Lastres2026Aug}.
To determine whether they form symmetric $k$-designs, we will compare these manifolds to the ones associated to the commutants of Eq.~\eqref{eq:design-commutant}, which we can characterize through Theorem~\ref{th:2}.
We also apply the same strategy to obtain the $4$-commutant of Clifford circuits, where, even though the effective Hamiltonian is ferromagnetic, the gate set does not form a $4$-design since the manifold does not match the one expected.
All the statements below are obtained by computer-algebra computations, which are available in Ref.~\cite{zenodoalgebranotebooks}.
Note that while this strategy generally works very well for small $k$, we expect it to get computationally harder with increasing $k$.
While the systems that we will study here form $k$-designs for $k=1,2$ at all system sizes, it is known that---due to locality of the interactions---for large $k$ they can only become $k$-designs for $L\geq L_0$~\cite{mitsuhashi2025unitary, liu2024unitary}; in this case, the associated effective Hamiltonians will only be eventual ferromagnets, as in Definition~\ref{def:asy-ferro}.
However, we will not explicitly illustrate such examples here.
%
%%%%%%%%%%%%%%%%%%%

\subsection{Spin-half $U(1)$-symmetric evolution}
On a spin-$\frac{1}{2}$ many-body system, consider the set of two-site local Hamiltonian terms
\begin{equation}\label{eq:generators-u1}
    \{h_{\alpha, ij}\} =  \{X_iX_j+Y_iY_j,X_iY_j-Y_iX_j,I_iZ_j,Z_iI_j,Z_iZ_j\}
\end{equation}
which commute with the $U(1)$ symmetry charge $Q=\sum_{i=1}^L Z_i$, where $\{I,X,Y,Z\}$ are the Pauli matrices.
Random dynamics generated by continuous gate sets obtained by exponentiating these terms was used in Ref.~\cite{Lastres2026Aug} as a model of generic charge-conserving evolution.
From the definition Eq.~\eqref{eq:super-ham}, we identify that $\tilde H^{(k)}$ commutes on every site with the operator $Z_i^{\ot 2k}$, since $Z_i$ either commutes or anticommutes with every term in the set of generators Eq.~\eqref{eq:generators-u1}~\cite{Lastres2026Aug}.
We now prove that for $k=1$ and $k=2$ the corresponding effective Hamiltonian $\tilde H^{(k)}$ is ferromagnetic and that the gate set forms a symmetric $k$-design (Ref.~\cite[Notebook 5]{zenodoalgebranotebooks}).
\paragraph*{$k = 1$ case.}
All ground states of $\tilde H^{(1)}$ on two sites lie in the subspace $\mrm{Sym}^2(W)$ with $W=\mrm{span}\{\ket{\up\up},\ket{\dn\dn}\}$, which is the $Z_i^{\ot 2}=+1$ symmetry sector.
In this subspace $\tilde H^{(1)}$ acts exactly as the Heisenberg ferromagnet that we discussed in Sec.~\ref{sec:applications}~\cite{moudgalya2024}.
The ground state manifold is therefore the Bloch sphere corresponding to the operators $(x\ketbra{\up}{\up}+y\ketbra{\dn}{\dn})^{\ot L}$ and the commutant has dimension $L+1$.
According to Eq.~\eqref{eq:design-commutant}, to show that the gate set is a symmetric $1$-design, we need to show that
\begin{equation}
    \mrm{Com}_{\mc U}^{(1)}=\mrm{span}\big\{(x\ketbra{\up}{\up}+y\ketbra{\dn}{\dn})^{\ot L},\;(x,y)\in\mb C^2\big\} \stackrel{?}{=} \mrm{span}\big\{e^{i\theta Q},\;\theta\in\mb R\big\}.
\end{equation}
In the vectorized notation of Eq.~\eqref{eq:vectorization}, both  sides of this equation are of the form $\mrm{span}\{\ket{v}^{\ot L}\!\!,\;\ket v\in X\}$ where $X=\{x\ket{\up\up}+y\ket{\dn\dn},\;(x,y)\in\mb C^2\}$ and $X=\{e^{i\theta}\ket{\up\up}+e^{-i\theta}\ket{\dn\dn},\;\theta\in\mb R\}$ respectively.
Writing the single-site vectors in $W$ as $\ket v=x\ket{\up\up}+y\ket{\dn\dn}$, we can prove the equality with Theorem~\ref{th:2}, by showing that both sets have the same ideal $I_\mrm{hom}(X)$, i.e., that the same homogeneous polynomials in two variables $x$ and $y$ vanish on both.
For the first set, the ideal is trivially zero.
For the second, a homogeneous polynomial $P(x,y)$ of degree $L$ will satisfy $P(e^{i\theta},e^{-i\theta})=e^{-iL\theta}P(e^{i2\theta},1)$, and $P(z,1)=p(z)$ is a polynomial of a single variable.
For $p(z)$ to vanish on the continuous set $z=e^{i2\theta}$ we must necessarily have $p(z)=0$, which then implies $P(x,y) = 0$.
Thus, the equality is satisfied and the circuit forms a symmetric $1$-design.

\paragraph*{$k = 2$ case.}
All ground states of $\tilde H^{(2)}$ on two sites lie in the subspace $\mrm{Sym}^2(W)$ with
\begin{equation}
    W=\mrm{span}\{\ket{\up\up\up\up},\ket{\up\up\dn\dn},\ket{\up\dn\dn\up},\ket{\dn\up\up\dn},\ket{\dn\dn\up\up},\ket{\dn\dn\dn\dn}\},
\end{equation}
and this subspace is a symmetry sector of the effective Hamiltonian.
If we parametrize the states in $W$ with coordinates $(x_1,\cdots ,x_6)$, we find that the polynomial ideal associated to $\tilde H^{(2)}$ is
\begin{equation}
    \mf h=\langle\, (x_1x_6-x_2x_5-x_3x_4),\ x_2x_3,\ x_2x_4,\ x_3x_5,\ x_4x_5\,\rangle\subset S^6.
\end{equation}
This ideal is radical, and therefore $\tilde H^{(2)}$ is ferromagnetic and the $2$-commutant has dimension $2L^2+4L$, as can be seen from its Hilbert polynomial (Ref.~\cite[Notebook 5]{zenodoalgebranotebooks}).
The ground state manifold $M_\mrm{GS}=V(\mf h)$ is the union of two smooth manifolds defined as the vanishing varieties of ${\langle (x_1x_6-x_2x_5),x_3,x_4\rangle}$ and ${\langle (x_1x_6-x_3x_4),x_2,x_5\rangle}$, since the monomials in $\mf h$ indicate that $x_2=x_5=0$ or $x_3=x_4=0$.
Here, the ideal $\langle\, xy-wz\,\rangle\subset S^4$ can be interpreted as the set of $2\times 2$ matrices with zero determinant, i.e., matrices of the form $\ketbra{a}{b}$ for $\ket a,\ket b\in\mb C^2$ which have the structure $\mb{CP}^1\times\mb{CP}^1 \cong {\mb S^2\times\mb S^2}$~\cite{Lastres2026Aug}.
They also intersect at the two points on the projective manifold that satisfy $x_2 = x_3 = x_4 = x_5 = 0$ and $x_1 x_6 = 0$, which corresponds to the states $\ket{\up\up\up\up}$ and $\ket{\dn\dn\dn\dn}$, referred to as the replicated \textit{frozen states} $\ket\up$ and $\ket\dn$ in Ref.~\cite{Lastres2026Aug}.
This is precisely the structure predicted by Eq.~\eqref{eq:design-commutant}, where the product ${\mb S^2\times\mb S^2}$ corresponds to two copies of the $U(1)$ $k=1$ commutant studied above, the two smooth `branches' of the manifold correspond to the two permutations $e,\eta\in S_2$, and the intersection points are exactly the operators in ${\mb S^2\times\mb S^2}$ which are invariant under permutations $\mc S_\sigma$.
Indeed we showed in Ref.~\cite{Lastres2026Aug} how to construct the $k$-commutant manifold  from the $k=1$ commutant manifold for an ensemble forming a symmetric $k$-design.
Since this is precisely the ground state manifold of $\tilde H^{(2)}$, our analysis shows that the unitary ensemble generated by exponentiating the gate set of Eq.~\eqref{eq:generators-u1} forms a symmetric 2-design.
%

%%%%%%%%%%%%%%%%%%%

\subsection{Spin-half $SU(2)$-symmetric evolution}
Consider a spin-$\frac{1}{2}$ many-body system with the $SU(2)$ symmetry generator $\vec S=\sum_i \vec S_i$ and $\vec S_i=\frac{1}{2}\big(X_i,Y_i,Z_i\big)$.
Up to a constant, the only nontrivial $SU(2)$-symmetric two-site interaction is the Heisenberg exchange term
\begin{equation}
    \{h_{ij}\} = \{X_iX_j+Y_iY_j+Z_iZ_j\},
\end{equation}
which was used in Ref.~\cite{Lastres2026Aug} as the generator of a unitary ensemble to model random $SU(2)$-symmetric dynamics.
As for the $U(1)$-symmetric circuit, we prove that for $k=1$ and $k=2$ the effective Hamiltonian $\tilde H^{(k)}$ is ferromagnetic and that the gate set forms a symmetric $k$-design (Ref.~\cite[Notebook 6]{zenodoalgebranotebooks}).

\paragraph*{$k=1$ case.}
On two sites, $\tilde H^{(1)}$ has $10$ permutation-symmetric ground states, i.e., its degenerate ground state space on two sites is the whole space of symmetric states $\mrm{Sym}^2(\mb C^4)$.
Indeed, $\tilde H^{(1)}$ is proportional to the projector onto its complement $\Lambda^2(\mb C^4)$~\cite{PhysRevB.108.054307,moudgalya2024}.
Therefore $\mf h$ is the zero ideal $\langle 0\rangle\subset S^4$, which is trivially radical and corresponds to the ground state manifold $M_\mrm{GS}=\mb{CP}^3$, corresponding to having $\mc K_L=\mrm{Sym}^L(\mb C^4)$, whose dimension is $\binom{L+3}{3}$.
Similarly to the $U(1)$ case, in order to verify that the system is an $SU(2)$-symmetric $1$-design, we ensure that 
\begin{equation}
    \mrm{Com}_{\mc U}^{(1)}=\mrm{span}\big\{(x\ketbra{\up}{\up}+y\ketbra{\dn}{\dn}+z\ketbra{\dn}{\up}+w\ketbra{\up}{\dn})^{\ot L},\;(x,y,z,w)\in\mb C^4\big\} \stackrel{?}{=} \mrm{span}\big\{e^{i\vec\theta\cdot \vec S},\;\vec\theta\in\mb R^3\big\}.
\end{equation}
Since $\mf h$ is the zero ideal, this can again be proven using Theorem~\ref{th:2} by showing that no non-zero homogeneous polynomial vanishes on the $SU(2)$ group, seen as a subset of $\mrm{End}(\mb C^2)\cong\mb C^4$.
To do so we start by parametrizing the global $SU(2)$ group matrices in terms of Pauli matrices as $(x_0I+ix_1X+ix_2Y+ix_3Z)^{\ot L}$ such that $x_i\in\mb R$ and $\sum_i x_i^2=1$, which geometrically is the unit sphere $\mb S^3$ in $\mb R^4$.
If a homogeneous polynomial $P(x_0,x_1,x_2,x_3)$ vanishes on all points of $\mb S^3$, then it also vanishes on all points of $\mb R^4$, since $P(\lambda x_0,\lambda x_1,\lambda x_2,\lambda x_3)=\lambda^LP(x_0,x_1,x_2,x_3)$, and if a polynomial vanishes for any choice of real variables, then the polynomial is zero.
Thus, the equality is satisfied and the circuit forms a symmetric $1$-design.

\paragraph*{$k=2$ case.}
The effective Hamiltonian $\tilde H^{(2)}$ has a much more complex structure compared to the cases studied above, however computing its properties with the help of CAS software is straightforward and does not require additional effort compared to the previous cases (see Ref.~\cite[Notebook 6]{zenodoalgebranotebooks}).
Here the two-site Hamiltonian can be shown to have $118$ permutationally-symmetric ground states on two sites, and by computing its ideal $\mf h\subseteq S^{16}$ we can verify that it is radical and show that the Hamiltonian is ferromagnetic for all $L$, with a ground state degeneracy equal to 
\begin{equation}
    \mrm{dim}\big(\mrm{Com}^{(2)}_{\mc U}\big)=2\,\binom{L+3}{3}^2\!-(L+1)^4\;\;\text{for}\;\;L>2,
\end{equation}
which is obtained using its Hilbert polynomial.
To prove that the gate set forms a symmetric $2$-design, we now opt for a simpler strategy than in the previous cases.
Since every gate is $SU(2)$-symmetric, the $2$-commutant $\mrm{Com}^{(2)}_{\mc U}$ of the gate set always contains the set of Eq.~\eqref{eq:design-commutant}, and proving that the gate set forms a symmetric $2$-design amounts to proving that the two spaces are equal.
Since one commutant contains the other, it suffices to show that their dimensions coincide for all system sizes $L$.
As shown in Ref.~\cite{Lastres2026Aug}, the commutant of Eq.~\eqref{eq:design-commutant} is spanned by states associated with the manifold $(\mb{CP}^3)^{\times 2}\cup(\mb{CP}^3)^{\times 2}$ where the two $(\mb{CP}^3)^{\times 2}$ branches intersect on a $(\mb{CP}^1)^{\times 4}$ submanifold.
Each branch, labeled by $\sigma\in\{e,\eta\}=S_2$, consists of the states $\mc S_\sigma(\ket{v_1}\ot\ket{v_2})$ with $\ket{v_1},\ket{v_2}\in\mb C^4$, where each $\ket{v_i}^{\ot L}$ is an element of $\mrm{Com}^{(1)}_{\mc U}$.
The intersection submanifold $(\mb{CP}^1)^{\times 4}$ is composed of states $\ket{c_1}\ot\ket{c_2}\ot\ket{c_3}\ot\ket{c_4}$ with $\ket{c_i}\in\mb C^2$, which belong to both the $\sigma=e$ and the $\sigma=\eta$ families.
Each branch thus contributes $\binom{L+3}{3}^2$ linearly independent states to the commutant, and the intersection accounts for $(L+1)^4$ states that are counted twice, which in total amounts to a commutant dimension of $2\binom{L+3}{3}^2-(L+1)^4$, thus proving the equality.
In general, matching the dimensions of the expected commutant to those of the ground state space of the effective Hamiltonian, which are given by the Hilbert function of $\mf h$ that can be computed with CAS software, is the simplest strategy to prove design properties.

%%%%%%%%%%%%%%%%%%%

\subsection{Clifford evolution}
As a final application, we consider the Clifford gate set, i.e., circuits generated by the single-qubit Hadamard $\mrm H$ and the phase $\mrm S$, and the two-qubit controlled-$Z$ gates given by
\begin{equation}
    \mrm H=\frac{1}{\sqrt2}\begin{pmatrix}1&1\\1&-1\end{pmatrix},\qquad \mrm S=\begin{pmatrix}1&0\\0&i\end{pmatrix},\qquad\mrm{CZ}=\mrm{diag}(1,1,1,-1).
\end{equation}
Clifford circuits play a central role in quantum error correction, are easy to classically simulate, and motivate the resource theory of non-stabilizerness or magic~\cite{Gottesman1997May,Aaronson2004Nov,Bravyi2005Feb,Veitch2014Jan,Leone2022Feb}.
The Clifford group forms a unitary $3$-design, but fails to be a $k$-design for $k\geq4$~\cite{webb2016clifford,zhu2017multiclifford}.
Complete descriptions of the $k$-commutant for arbitrary $k$ and $L$ are also known in the literature~\cite{gross2021clifford,bittel2025clifford}.
From these expressions it is easy to deduce that the Clifford $k$-commutants are spanned by a finite family of uniform product states.
Therefore we expect the associated effective Hamiltonians [e.g., as defined in Eq.~\eqref{eq:eff-ham-projj}] to be ferromagnetic.
Our framework can be straightforwardly used to show that the Clifford group forms a unitary $k$-design for $k \leq 3$.
However, here due to the structure of the Clifford commutant, we can also explicitly compute the commutant for higher $k$, where it does not form a $k$-design.
We demonstrate this fact for $k=4$ within our framework (Ref.~\cite[Notebook 7]{zenodoalgebranotebooks}).
Recall from Eq.~\eqref{eq:unitary-comm} that the $k$-commutant is the set of states $\ket{Y}\in\mc H_L=\mc B_L^{\ot 2k}$ that satisfy the stabilizer conditions $(U\ot U^*)^{\ot k}\ket Y = \ket Y$.
As a first step, we can use the stabilizer conditions $\mrm H^{\ot 8}\ket{v}=(\mrm S\ot \mrm S^*)^{\ot 4}\ket{v}=\ket v$ on vectors $\ket v\in \mc H_1=(\mb C^2)^{\ot 8}$ to restrict the local Hilbert space dimension from $256$ to $15$.
The subspace $\tilde{\mc H}_L\cong(\mb C^{15})^{\ot L}$ is the $4$-commutant of the single-qubit operations in the Clifford group.
The Clifford $4$-commutant is then
\begin{equation}
    \mrm{Com}^{(4)}_{\mc U} \cong \big\{\ket Y\in\tilde{\mc H}_L:\Pi^{\ot L}\,\mrm{CZ}^{\ot 8}_{ij}\,\Pi^{\ot L}\ket Y = \ket Y,\forall \langle ij\rangle\big\},
\end{equation}
where $\Pi$ is the projector onto $\tilde{\mc H}_1$.
Since $\mrm{CZ}^{\ot 8}$ is Hermitian and its spectrum is $\{\pm 1\}$, this condition is equivalent to $\tilde H\ket Y = 0$, where
\begin{equation}
    \tilde H=\frac{1}{2}\sum_{\langle ij\rangle}\big(\1_{\tilde {\mc H}_L}-(\Pi_i\ot \Pi_j)\,\mrm{CZ}^{\ot 8}_{ij}\,(\Pi_i\ot \Pi_j)\big)
\end{equation}
is a frustration-free positive semidefinite Hamiltonian as in Eq.~\eqref{eq:ffham}.
We find that $\tilde H$ satisfies all hypotheses of Theorem~\ref{th:1}: its two-site ground state is a $29$-dimensional subspace of $\mrm{Sym}^2(\mb C^{15})$, and its associated ideal $\mf h\subset S^{15}$ is radical (see Ref.~\cite[Notebook 7]{zenodoalgebranotebooks}).
Thus $\tilde H$ is ferromagnetic as expected, and its ground state manifold $M_\mrm{GS}=V(\mf h)$ is found to be a collection of $30$ points in $\mb{CP}^{14}$.
The Hilbert polynomial for a radical ideal whose variety is a discrete set of points is simply the cardinality of the set, and indeed we find that $\mrm{dim}(\mrm{Com}^{(4)}_{\mc U})=30$ for $L>2$, consistent with earlier results~\cite{bittel2025clifford}.
This is larger than the expected commutant of Eq.~(\ref{eq:design-commutant}), which would have a dimension of $4!=24$ since the Clifford gates do not have any symmetry.

%%%%%%%%%%%%%%%%%%%

\subsection{Higher spin $U(1)$-symmetric evolutions}
We previously discussed the geometry of the $U(1)$ commutant for a model on a spin-$\frac{1}{2}$ many-body system, and showed that its commutant manifold is a sphere $\mb S^2$ (or more properly the projective line $\mb{CP}^1$).
We will now discuss the more general geometric structure of the $U(1)$ commutant at $k=1$ for many-body systems with different local $U(1)$ representations.
We also discussed some features of the $k\geq2$ commutants for general  $U(1)$ representations in Ref.~\cite{Lastres2026Aug}.
Let us consider a system composed of $r$-dimensional qudits labelled by $\{\ket{n},\;1\leq n\leq r\}$ with on-site charges $\{\mu_n\}$ such that
\begin{equation}
    \mu_1\leq \dots\leq \mu_r\quad (\mu_n\in\mb Z).
\end{equation}
The spin-$\frac{1}{2}$ case studied so far corresponds to a local representation with charges $\mu_{\up/\dn}=\pm 1$.
The associated commutant as defined in Eq.~\eqref{eq:design-commutant} is
\begin{equation}
    \mrm{span}\{e^{i\theta Q},\ \theta\in\mb R\},\quad\text{with}\quad Q=\sum_i q_i\quad\text{and}\quad q=\sum_{n=1}^r\mu_n\ketbra{n}{n},
\end{equation}
and the associated commutant manifold will therefore be according to Theorem~\ref{th:2} the vanishing variety of $I_\mrm{hom}(X)$, where $X=\{\sum_{n=1}^r e^{i\theta\mu_n}\ket{nn},\ \theta\in\mb R\}\subseteq(\mb C^r)^{\ot 2}$.
Since $e^{i\theta q}=\sum_{\mu}e^{i\theta\mu}\,\Pi_\mu$, where $\Pi_\mu=\sum_{n=1}^r \delta_{\mu,\mu_n}\ketbra{n}{n}$ is the projector onto the local sector of charge $\mu$, the set $X$ lies in the subspace spanned by the vectorized projectors $\ket{\Pi_\mu}$, with one vector per distinct charge $\mu$.
We therefore parametrize states there as $\ket v=\sum_\mu y_\mu\ket{\Pi_\mu}$, which is equivalent to working with a local representation in which all charges are distinct.
Hence, without loss of generality, let $0=\mu_1<\dots<\mu_r$ be distinct charges, and let $\gcd(\{\mu_n\})=1$, since shifting all charges by the same amount only multiplies $\ket v$ by an overall phase, and rescaling all charges $\mu$ by the same factor only reparametrizes $\theta$.
In these variables, a homogeneous polynomial $P$ vanishes on $X$ if and only if $p(t)=P(t^{\mu_1},\dots,t^{\mu_r})$ vanishes for all $t=e^{i\theta}$.
Since $p$ is a polynomial in $t$ with infinitely many zeros, it then vanishes for all $t$, exactly as in the spin-$\frac{1}{2}$ case.
The commutant manifold is therefore
\begin{equation}\label{eq:monomial-curve}
    M_{\{\mu\}}=\overline{\big\{[t^{\mu_1}:\dots:t^{\mu_r}]:\;t\in\mb C^*\big\}}\subseteq\mb{CP}^{r-1},
\end{equation}
which is known in algebraic geometry as a projective monomial curve~\cite{Cox2025,Eisenbud}.
The closure here simply adds the limit points $[1:0:\dots:0]$ and $[0:\dots:0:1]$, corresponding to the projectors onto the sectors of minimum and maximum charge respectively.
This is a map from $\mb{CP}^1$ into $\mb{CP}^{r-1}$, which does not however generally preserve the metric structure of $\mb{CP}^1$, and can even be singular.
We provide a couple of examples below.
\paragraph*{Spin-$s$ representations.}
For a spin-$s$ qudit, the charges are $\{0,1,\dots,2s\}$, and $M_{\{\mu\}}$ is the rational normal curve of degree $2s$~\cite{Cox2025,Eisenbud}.
This is the smooth image of $\mb{CP}^1$ under the embedding $[1:t]\mapsto[1:t:t^2:\dots:t^{2s}]$ into $\mb{CP}^{2s}$, and is thus isomorphic to $\mb{CP}^1$ for all $s$, making the manifold structure independent of the spin $s$.
\paragraph*{Singular example.} 
For charges $\{0,1,3\}$, Eq.~\eqref{eq:monomial-curve} gives what is known as the cuspidal cubic
\begin{equation}
    M_{\{\mu\}}=\{[y_0:y_1:y_3]\in\mb{CP}^2:\;y_1^3=y_0^2y_3\},
\end{equation}
which has a cusp at $[0:0:1]$, the fully-polarized state of maximal charge~\cite{Lastres2026Aug}.
Note however, this manifold cannot arise as the ground state manifold of a two-site Hamiltonian, and requires three-site terms in the gate set in order for it to form a $U(1)$-symmetric $1$-design:
for example, a gate implementing the transition $\ket{111}\leftrightarrow\ket{030}$.

\section{Proofs and Technical Discussion} % MARK: 4. ALGEBRA
\label{sec:algebra}

\subsection{Permutation symmetric states as polynomials}\label{subsec:permsympoly} % MARK: *formalism

To work with Hamiltonians that satisfy the condition Eq.~\eqref{eq:gssym} it is useful to translate the linear conditions which define the ground state space $\mc K_L$ into polynomial language. 
In this section we introduce the formalism which allows this mapping~\cite{Eisenbud,Bernardi2018Dec}.
We start by stating a simple lemma (we provided a proof in Ref.~\cite{lastres2026geometryfreefermioncommutants}).

\begin{lemma}[Local permutation symmetry implies global permutation symmetry]\label{lem:1}
Consider a Hamiltonian as in Eq.~\eqref{eq:ffham}, and let $h$ satisfy Eq.~\eqref{eq:gssym}.
Then, if adjacent sites $\langle ij\rangle$ form a connected graph, the ground state space $\mc K_L$ is contained in the vector space of permutationally-invariant states $\mrm{Sym}^L(\mb C^d)$ and is determined by
\begin{equation}
	\mc K_L = \{\ket\psi\in\mrm{Sym}^L(\mb C^d):h_{\tilde\imath\tilde\jmath}\ket\psi=0\},\label{eq:symmetrized-condition}
\end{equation}
where $\tilde\imath\tilde\jmath$ are any two sites that are not necessarily adjacent.
\end{lemma}
\noindent This Lemma will be useful in proving Theorem~\ref{th:1}, since we can therefore use Eq.~\eqref{eq:symmetrized-condition} to restrict ourselves to the space of states $\ket\psi\in\mrm{Sym}^L(\mb C^d)$, which we will now show to be naturally equivalent to the space $S_L^d$ of homogeneous polynomials of degree $L$ \cite{Eisenbud,Bernardi2018Dec}.

\subsubsection{Basic definitions}
Let $\{\ket n\}$ be the computational basis for $\mb C^d$.
Then to any vector $\ket v\in\mb C^d$ we associate a linear polynomial as follows:
\begin{equation}
	P_{\ket v}(\bm x)\defn\sum_{n=1}^d v_n x_n
\label{eq:polynomialdefn}
\end{equation}
where $\bm x$ denotes $(x_1,...,x_d)$. 
Similarly, to any symmetric state $\ket{\psi}\in \mrm{Sym}^L(\mb C^d)$ we will associate a homogeneous polynomial $P_{\ket\psi}(\bm x)$ of degree $L$, whose coefficient of the term $\prod_{n}x_{n}^{a_n}$ is equal to 
\begin{equation}\label{eq:polynomialdefn-big}
	\frac{L!}{a_1!...a_d!}\langle \{a_n\} | \psi\rangle, \quad\text{where}\;\; \ket{\{a_n\}}\defn\bigotimes_{n=1}^d \ket{n}^{\otimes a_n}\;\;\;\text{and}\;\;\sum_{n=1}^d {a_n} = L,
\end{equation}
where the order of the product defining $\ket{\{a_n\}}$ is not important, since $\ket\psi$ is symmetric.
With this definition, we define two compatible operations that we will use:
\begin{itemize}
	\item The \textit{symmetric tensor product} maps perfectly onto the product of polynomials, i.e.,
	\begin{equation}	\ket{\psi_1}\cdot\ket{\psi_2}\defeq\mrm{Sym}(\ket{\psi_1}\ot\ket{\psi_2})\;\;\implies\;\;	P_{\ket{\psi_1}}P_{\ket{\psi_2}} = P_{\ket{\psi_1}\cdot \ket{\psi_2}},
	\end{equation}
    where $\mrm{Sym}(\cdot)$ is the projector onto $\mrm{Sym}^{L_1+L_2}(\mb C^d)$.
	In this way we find that 
    \begin{equation}
        P_{\ket{v}^{\ot L}}(\bm x)=P_{\ket{v}}(\bm x)^L=\left(\sum_{n=1}^d v_n x_n\right)^L.   
    \end{equation}
	\item 
    If $\ket{w}\in\mc H_K$ and $\ket{\psi}\in\mc H_L$ with $K\leq L$, then we can define the \textit{partial contraction} $_{1,...,K}\!\braket{w}{\psi}$ as the state in $\mc H_{L-K}$, obtained by performing an inner product on the first $K$ sites.
    If $\ket\psi$ is a symmetric state, then the outcome of the partial contraction will also be symmetric, i.e. an element of $\mrm{Sym}^{L-K}(\mb C^d)$, and the result will be independent of the choice of sites $\{i_1,...,i_K\}$ on which we choose to contract.
    In polynomial language, the partial contraction takes the simple form of applying a differential operator to a polynomial, up to normalization.
    If $Q\in S_K^d$ is a homogeneous polynomial of degree $K$ and $P\in S_L^d$ a homogeneous polynomial of degree $L$, we write the contraction as:
	\begin{equation}
		Q\circ P \defn Q(\bm \partial)P(\bm x)\in S_{L-K}^d,\;\;\implies\;\;P_{\ket{w}^*}\circ P_{\ket\psi}=\frac{L!}{(L-K)!}P_{\braket{w}{\psi}}, 
    \label{eq:overlaprelation}
	\end{equation}
    where $\bm \partial$ denotes $(\partial_{x_1},...,\partial_{x_d})$, and this can be used to extend $\braket{w}{\psi}$ to be zero if $K>L$.
\end{itemize}
\subsubsection{Inverse systems and inner product in polynomial space}
For the proof of Theorem~\ref{th:1} it will be useful to introduce some additional notions relating to the partial contraction of polynomials. 
Given a polynomial ideal $\mf a$ (see Definition~\ref{def:ideal}), we define its inverse system~\cite{Bernardi2018Dec} to be the set of polynomials of any degree that vanish under partial contraction with polynomials in the ideal:
\begin{equation}
    \mf a^{-1} \defn \{P\in S^d\;|\,Q\circ P=0,\  \forall Q\in \mf a\}.
\end{equation}
Within the space $S^d_L$ of homogeneous polynomials of degree $L$ we also define a non-degenerate bilinear product~\cite{Bernardi2018Dec}
\begin{equation}\label{eq:bilinearprod}
    \langle Q,P\rangle \defn Q\circ P\in\mb C,
\end{equation}
where non-degeneracy can be easily checked on the monomial basis of $S^d_L$.
This bilinear product induces a notion of orthogonality in $S^d_L$, using which one can define the orthogonal complement $(\mf a_L)^\perp$ of $\mf a_L$, the homogeneous component of degree $L$ of the ideal $\mf a$.
From non-degeneracy of this product it follows that:
\begin{lemma}\label{lem:inversesys}
    For any homogeneous ideal $\mf a\subseteq S^d$, $(\mf a_L)^\perp = (\mf a^{-1})_L$.
\end{lemma}
\begin{proof}
By definition, $(\mf a_L)^\perp = \{P\in S^d_L\;|\, \langle Q, P\rangle=0,\ \forall Q\in \mf a_L\}$.
To prove the equality, we must therefore show that if $P\in S_L^d$ satisfies $\langle Q, P\rangle=0$ for all $Q\in \mf a_L$, then it satisfies $Q\circ P=0$ for all $Q\in \mf a$.
Since $\mf a$ is homogeneous, it is spanned by its homogeneous components,  and we need only verify this condition for homogeneous $Q\in \mf a_K$ for $K<L$ (for $K>L$, $Q\circ P$ is automatically zero).
If $R\in S_{L-K}^d$ then
\begin{equation}
    \langle R, Q\circ P \rangle = R\circ (Q\circ P) = (RQ)\circ P = 0
\end{equation}
where the last equality follows from the fact that the product $RQ\in \mf a_L$ by definition of ideal and $P \in (\mf a_L)^\perp$.
Since this is true for any $R \in S^d_{L-K}$, from non-degeneracy of the inner product, it thus follows that $Q\circ P=0$.
\end{proof}
A second important lemma that we will use is the following property of the inner product when acting on pure powers of linear polynomials:
\begin{lemma}\label{lem:pairing}
Let $\ket v\in\mb C^d$, then for any $Q\in S_L^d$ we have $\frac{1}{L!}\langle Q,(P_{\ket v})^L\rangle = Q(\bm v)$.
\end{lemma}
\begin{proof}
This follows from direct computation
\begin{equation}
    \frac{1}{L!}\langle Q,(P_{\ket v})^L\rangle = \frac{1}{L!}\,Q\circ (P_{\ket v})^L = \frac{1}{L!}\, Q(\bm\partial) \left(\sum_{n=1}^d v_nx_n\right)^L = \sum_{\{a_n\}} Q_{\{a_n\}} \frac{1}{L!} \prod_{n=1}^{d} \partial_{x_{n}}^{a_n} \left(\sum_{n=1}^d v_nx_n\right)^L = Q(\bm v),
\end{equation}
where we have used the fact that $\sum_{n=1}^d{a_n} = L$ by definition.
\end{proof}

\subsection{Proof of Theorem \ref*{th:1}}\label{subsec:th1proof} % MARK: *th1
\noindent With the algebraic set up of Sec.~\ref{subsec:permsympoly}, we can now formulate Eq.~\eqref{eq:symmetrized-condition} in polynomial language.
We first show a few useful Lemmas.
\begin{lemma}[Characterization of symmetric ground state spaces]\label{lem:horth}
Let $H$ be a Hamiltonian as in Eq.~\eqref{eq:ffham} which satisfies Eq.~\eqref{eq:gssym} and let $\mf h$ be as in the statement of Theorem~\ref{th:1}. Then under the isomorphism of symmetric states in $\mrm{Sym}^L(\mb C^d)$ and homogeneous polynomials in $S^d_L$ of Eq.~\eqref{eq:polynomialdefn-big}, and the inner product of Eq.~\eqref{eq:bilinearprod}, we can express the ground state space as:
\begin{equation}
	\mc K_L\cong (\mf h_L)^\perp. \label{eq:newcondition}
\end{equation}
\end{lemma}
\begin{proof}
First of all, Lemma~\ref{lem:1} implies that $\mc K_L\subseteq \mrm{Sym}^L(\mb C^d)$. Since Hermiticity of $h$ implies that its image is orthogonal to its kernel, i.e., $\mrm{Im}(h)\perp\mrm{ker}(h)$, we have
\begin{equation}
	\mathcal{K}_L = \{\ket{\psi} \in \mrm{Sym}^L(\mb C^d): \;_{1,2}\!\braket{w}{\psi}=0,\;\; \forall \ket{w}\in\mrm{Im}(h)\cap \mrm{Sym}^2(\mb C^d)\}.\label{eq:condorth}
\end{equation}
Notice that this is a partial contraction of the symmetric $L$-site state $\ket\psi$ with the $2$-site symmetric state $\ket w$.
If we apply the isomorphism of  Eq.~(\ref{eq:overlaprelation}) to Eq.~\eqref{eq:condorth} we obtain
\begin{equation}
	\mathcal{K}_L \cong \{P\in S_L^d\;|\, P_{\ket{w}^*}\circ P=0,\;\; \forall \ket w\in \mrm{Im}(h)\cap \mrm{Sym}^2(\mb C^d)\},
\end{equation}
where $P_{\ket{w}^*}$ is the homogeneous degree-2 polynomial associated to $\ket{w}^*$, and we have used the relation Eq.~(\ref{eq:overlaprelation}).
If we consider now the polynomials in Eq.~\eqref{eq:simple-system-poly} which generate $\mf h$, we can see that they have the form
\begin{equation}
    P_{(n-1)d+m}(\bm v)=(\bra{n}\ot\bra{m})\,h\,(\ket{v}\ot\ket{v})=\bra{w_{n,m}}\ket{v}^{\ot 2} = \mrm{Sym}\big(\!\bra{w_{n,m}}\big)\ket{v}^{\ot 2}
\end{equation}
where $\{\ket{w_{n,m}}\}$ are unnormalized vectors which span $\mrm{Im}(h)$, and so $\{\mrm{Sym}(\ket{w_{n,m}})\}$ will span $\mrm{Im}(h)\cap \mrm{Sym}^2(\mb C^d)$. Using Lemma~\ref{lem:pairing} we thus find that $P_{(n-1)d+m}(\bm v) = P_{\mrm{Sym}(\ket{w_{n,m}}^*)}(\bm v)$, which means that the ideal generated by all $P_{\ket w^*}$ is exactly $\mf h$.
The homogeneous ideal $\mf h$ then becomes the datum for our problem,
\begin{equation}
	\mc K_L \cong \{P\in S_L^d\;|\,Q\circ P=0,\  \forall Q\in \mf h\} = (\mf h^{-1})_L,
\end{equation}
and using Lemma~\ref{lem:inversesys}, we finally prove $\mc K_L\cong(\mf h^{-1})_L=(\mf h_L)^\perp$.
\end{proof}

To conclude the proof, we must show that under the hypotheses of the theorem, Eq.~\eqref{eq:mynicecondition} holds for $X=M_\mrm{GS}$ (see Definition~\ref{def:gsman}), if and only if $\mf h$ is a radical ideal. This will follow from the following lemma.
\begin{lemma}[Characterization of uniform product state spaces]\label{lem:gsman-radical}
Given a projective variety $X\subseteq\mb{CP}^{d-1}$, under the isomorphism of symmetric states in $\mrm{Sym}^L(\mb C^d)$ and homogeneous polynomials in $S^d_L$ of Eq.~\eqref{eq:polynomialdefn-big}, and the inner product of Eq.~\eqref{eq:bilinearprod}, we can characterize the space spanned by uniform product states parametrized by $X$ in terms of its vanishing ideal $I(X)$ as: \begin{equation}
	\mrm{span}\{\ket{v}^{\ot L},\ \ket{v}\in X\}\cong (I(X)_L)^\perp.\label{eq:newferrocondition}
\end{equation}
\end{lemma}
\begin{proof}
Under the isomorphism of Eq.~\eqref{eq:polynomialdefn-big}, we have that $\mrm{span}\{\ket{v}^{\ot L},\ \ket{v}\in X\}\cong\mrm{span}\{(P_{\ket v})^L,\ \ket v\in X\}$.
From Lemma~\ref{lem:pairing} we have that:
\begin{equation}
	I(X)_L = \{Q\in S^d_L\;|\,0=Q(\bm v)=\tfrac{1}{L!}\langle Q,(P_{\ket v})^L\rangle,\ \forall \ket v\in X\}.
\end{equation}
In other words, $I(X)_L$ is the orthogonal complement of $\{(P_{\ket{v}})^L,\ \ket v\in X\}$, and so
\begin{equation}
	(I(X)_L)^\perp = \mrm{span}\{(P_{\ket v})^L,\ \ket v\in X\},
\end{equation}
which concludes the proof.
\end{proof}
\noindent With these lemmas, we can now finally prove the theorem.
\begin{proof}[Proof of Theorem~\ref{th:1}]
Recall the definition of radical ideal (Definition~\ref{def:radical}).
If $V(\mf a)$ is the vanishing variety of $\mf a$, then $I(V(\mf a))=\sqrt{\mf a}$ due to the Nullstellensatz (Remark~\ref{remark:null}).
Since $M_\mrm{GS}=V(\mf h)$, Lemmas~\ref{lem:gsman-radical} and~\ref{lem:horth} imply
\begin{equation}
    \mrm{span}\{\ket{v}^{\ot L},\ \ket{v}\in M_\mrm{GS}\} 
    \stackrel{\text{\ref*{lem:gsman-radical}}}{\cong}
    (I(M_\mrm{GS})_L)^\perp
    =
	((\sqrt{\mf h})_L)^\perp
	\subseteq
	(\mf h_L)^\perp
	\stackrel{\text{\ref*{lem:horth}}}{\cong}
	\mc K_L.\label{eq:asdfg}
\end{equation}
The equality only holds if $\mf h_L=(\sqrt{\mf h})_L$, since the bilinear product of Eq.~\eqref{eq:bilinearprod} is non-degenerate, and since $\mf h$ is homogeneous, it is radical if and only if $\mf h_L=(\sqrt{\mf h})_L$ for all $L$.
For $L\geq 2$ (since $\mc K_L$ is only defined then) this equality is exactly the ferromagnetic condition Eq.~\eqref{eq:mynicecondition}.
For $L=1$, the equality is equivalent to $\mrm{span}(M_\mrm{GS})=\mb C^d$, since $(\mf h)_1=\{0\}$ due to $\mf h$ being generated by homogeneous quadratic polynomials.

If $H$ is ferromagnetic, then we have $\mf h_L= (\sqrt{\mf h})_L$ for $L\geq 2$. 
Further, for $L = 1$, since in the statement of the theorem we assume that $\mc K_2\subseteq\mrm{Sym}^2(W)\implies W=\mb C^d$, if $H$ is ferromagnetic then we also have
\begin{equation}
    \mc K_2\subseteq\mrm{Sym}^2(\mrm{span}(M_\mrm{GS}))\implies \mrm{span}(M_\mrm{GS})=\mb C^d \implies \mf h_1=(\sqrt{\mf h})_1.
\end{equation}
Hence if $H$ is ferromagnetic, $\mf h$ is radical.
If $H$ is not ferromagnetic then at least for some $L\geq 2$, $\mf h_L\neq (\sqrt{\mf h})_L$, and so $\mf h$ is not radical. This concludes the proof of the equivalence in Theorem~\ref{th:1}.
\end{proof}

The mathematical essence of this theorem can be summarized in a few words.
Given a homogeneous ideal $\mf h$, we can consider the embedding $\iota_L:v\mapsto v^{\ot L}$ of its vanishing variety $V(\mf h)\subseteq\mb C^d$ in $\mrm{Sym}^L(\mb C^d)$; this associates to every point in $V(\mf h)$ a uniform product state in $\mc H_L$.
Using the isomorphism $\mrm{Sym}^L(\mb C^d)\cong S^d_L$, and the property of the inner product Lemma~\ref{lem:pairing}, it follows that $\iota_L\big(V(\mf h)\big)\subseteq (\mf h_L)^\perp$, which is isomorphic to $\mc K_L$ due to Lemma~\ref{lem:horth}.
Lemma~\ref{lem:gsman-radical} finally implies that $\mathrm{span}(\iota_L(V(\mf h)))=(\mf h_L)^\perp$ if and only if $\mf h_L=(\sqrt{\mf h})_L$.
\subsection{Proof of Theorem \ref*{th:2}}\label{subsec:th2proof} % MARK: *th2
\begin{proof}[Proof of Theorem~\ref{th:2}]
Let $\mc F_L=\{\ket v^{\ot L},\ \ket v\in X\}^\perp$ where the orthogonal complement is taken within $\mrm{Sym}^L(\mb C^d)$.
From the algebraic setup discussed in Sec.~\ref{subsec:permsympoly}, we have that $\langle w| v\rangle^{\ot L}=P_{\ket{w}^*}(\bm v)$, therefore
\begin{equation}
    \ket w\in\mc F_L\iff \forall\ket v\in X : P_{\ket{w}^*}(\bm v)=0.
\end{equation}
Thus, the map $\bra w\leftrightarrow P_{\ket w^*}$ is a linear isomorphism between $\mc F_L^*$ and the vector space $(I_\mrm{hom}(X))_L$ of all homogeneous polynomials of degree $L$ which vanish on $X$:
\begin{equation}
    \{P_{\ket w^*}:\ket w\in \mc F_L\} = (I_\mrm{hom}(X))_L.
\end{equation}
The ground state manifold $M_\mrm{GS}$, by definition, is the set of all points $\ket v\in\mb{CP}^{d-1}$ such that $\ket v^{\ot L}\in\mc K_L$ for all $L\geq 2$.
Let us assume that $\mc K_L =\mrm{span}\{\ket v^{\ot L},\ \ket v\in X\}=\mc F_L^\perp$.
Then $\ket v$ will belong to $M_\mrm{GS}$ if and only if for all $L\geq 2$, $\ket v^{\ot L}$ is orthogonal to $\mc F_L$, i.e., if all the homogeneous polynomials $P_{\ket{w}^*}$ vanish on $\bm v$.
The degree-one component imposes no further constraint on $M_\mrm{GS}$, since for any $P\in (I_\mrm{hom}(X))_1$, $P(\bm v)=0$ if and only if $P(\bm v)^2=0$, and $P^2\in (I_\mrm{hom}(X))_2$.
Hence, $M_\mrm{GS}$ is the vanishing projective variety of the homogeneous ideal $I_\mrm{hom}(X)$.
Vice versa, if $M_\mrm{GS}=V(I_\mrm{hom}(X))$, then by Hilbert's Nullstellensatz $I_\mrm{hom}(X)_L=I(M_\mrm{GS})_L$, since both ideals are radical by definition.
Taking the orthogonal complement of both, we find that the subspaces $\mrm{span}\{\ket v^{\ot L}:\ \ket v\in X\}$ and $\mc K_L=\mrm{span}\{\ket v^{\ot L}:\ \ket v\in M_\mrm{GS}\}$ are equal for every $L\geq 2$.
\end{proof}
\section{Discussion and Outlook}\label{sec:conclusion}
In this work, we derived sufficient conditions for a frustration-free Hamiltonian to be \textit{ferromagnetic}, i.e., for its ground space to be spanned by a (possibly continuous) family of uniform product states.
This generalizes the structure of the spin-$1/2$ Heisenberg ferromagnet, whose ground space is spanned by uniform product states of spin-coherent states.
We also gave an efficient way to characterize the corresponding ground-state manifold from the local terms of the Hamiltonian, namely the projective variety associated with this set of uniform product states; for the spin-$1/2$ Heisenberg ferromagnet, this variety is simply the Bloch sphere.
Unlike smooth manifolds, however, such projective varieties can in general have singularities, as we illustrate with many examples.
In technical terms, this characterization was enabled by a well-known mapping between permutation-symmetric many-body states and polynomials, reviewed in Sec.~\ref{subsec:permsympoly}.
This allowed us to express the polynomial ideals $\mf h$ defining these varieties in terms of the structure of the local terms of the Hamiltonian, and the polynomials that describe these degenerate ground states themselves, for all system sizes, were then found to be encoded in the inverse system $\mf h^{-1}$ of this ideal.
We then applied these results to $k$-replica effective Hamiltonians built from a set of local unitaries, whose ground states span the $k$-commutant (symmetry algebra of $k$ replicas) of the unitary ensemble generated by those unitaries.
This allows us to rigorously establish whether such ensembles form $k$-designs and, in the many cases where the ground states are ferromagnetic, to determine the geometry of the $k$-commutant.
We illustrated this with several examples of unitary gates with on-site symmetries.
Several natural generalizations would be interesting to work out.
For example, similar methods could provide sufficient conditions for frustration-free Hamiltonians to have ground spaces spanned by uniform matrix product states of a fixed bond dimension~\cite{vanderstraeten2019tangent}, and could characterize the corresponding projective varieties, which we expect to form a more general class.
More broadly, one could go beyond uniform states and consider states with quasiparticle excitations on top of them.
As our simple example of the $W$ state shows, characterizing the ground-state structure in such cases may require going beyond algebraic varieties to objects such as schemes, which would be interesting to explore.
We expect such structures to be important for characterizing $k$-commutants in systems with more general symmetries, such as dipole or multipole symmetries~\cite{sala2020fragmentation, khemani2020localization, moudgalya2019thermalization, ogunnaike2023unifying, guardado2020subdiffusion, morningstar2020kineticallyconstrained, moudgalya2021spectral}.
The characterization of $k$-commutants of systems with typical on-site symmetries in terms of ferromagnetic effective Hamiltonians~\cite{Lastres2026Aug} also suggests a way to identify and study gate sets that deviate from the typical $k$-design behavior, or that possess unconventional, non-on-site symmetries, such as those underlying quantum many-body scars~\cite{serbyn2020review, papic2021review, chandran2022review, moudgalya2021review, moudgalya2022exhaustive}, Hilbert space fragmentation~\cite{read2007enlarged, sala2020fragmentation,khemani2020localization, moudgalya2019thermalization,  moudgalya2021review, moudgalya2022}, non-invertible symmetries~\cite{aasen2016topological, aasen2020topological, lootens2021MPO, lootens2021dualities} or beyond~\cite{moudgalya2026szm, delacretaz2026quantum, couvreur2022matrix}.
On a different note, many techniques introduced here can also be used to characterize quantum many-body scars~\cite{serbyn2020review, moudgalya2021review, chandran2022review}, which are atypical eigenstates of local Hamiltonians that violate the Eigenstate Thermalization Hypothesis (ETH).
In particular, many ``quasiparticle towers'' of scars~\cite{moudgalya2021review, chandran2022review} consist of orthogonal eigenstates $\{\ket{\psi_n}\}$ with energies $\{E_n\}$, often equally spaced~\cite{odea2020from, moudgalya2020eta, ren2020quasisymmetry,  odea2026equalspacing}, whose span $\text{span}_n\{\ket{\psi_n}\}$ is also spanned by a continuous family of uniform (matrix) product states that forms a manifold.
Initial states on this manifold remain on it under time evolution~\cite{ho2019periodic, choi2018emergent, iadecola2020quantum, michailidis2020slow,  ljubotina2022optimal, petrova2025finding}, which leads to atypical dynamics, in contrast to generic initial states, whose entanglement grows until they eventually thermalize.
While the manifolds in known examples of scars are typically simple, such as Bloch spheres, frustration-free Hamiltonians and ideals of the kind studied in this work could be used to construct scars whose manifolds are more general projective varieties, and the corresponding Hamiltonians.
It would then be interesting to study such examples and ask whether the geometry of these varieties, e.g., the presence of singularities, leads to new dynamical effects.
Beyond quasiparticle towers, scars can also appear as single quasiparticle states on top of a vacuum, such as in the $W$ state example we studied above, for which parent Hamiltonians have been completely characterized~\cite{gioia2025distinct}. 
This work suggests that parent Hamiltonians for all such structured examples of scars can also be characterized using polynomial ideals, providing an alternative to bond algebras~\cite{moudgalya2022exhaustive}.
We defer these explorations to separate works.
\section*{Acknowledgements} % MARK: ACKNOWLEDGEMENTS
\label{sec:acknowledgements}
We thank Livia Grammatica for useful discussions on algebraic geometry.
We acknowledge support from the Munich Quantum Valley, which is supported by the Bavarian state government with funds from the Hightech Agenda Bayern Plus, and the Munich Center for Quantum Science and Technology (MCQST), supported by the Deutsche Forschungsgemeinschaft (DFG, German Research Foundation) under Germany’s Excellence Strategy–EXC–2111–390814868.\\

\noindent \textit{AI disclosure}: Gemini 3.1 Pro was used to find the example Eq.~\eqref{eq:non-example1} of Sec.~\ref{subsubsec:nonex} (by simplifying \href{https://mathoverflow.net/q/141215}{Thomas Kahle's answer to MathOverflow question 141202}) and to help writing the Python/SageMath code.
No AI model was used for the derivation of the main results proven in Sec.~\ref{sec:algebra}.
\bibliography{refs}

@article{read2007enlarged,
  author = {N. Read and H. Saleur},
  title = {{Enlarged symmetry algebras of spin chains, loop models, and S-matrices}},
  journal = {Nuclear Physics B},
  year = {2007},
  volume = {777},
  number = {3},
  pages = {263--315},
  doi = {10.1016/j.nuclphysb.2007.03.007},
  url = {http://www.sciencedirect.com/science/article/pii/S0550321307001745}
}

@article{Gottesman1997May,
	author = {Gottesman, Daniel},
	title = {{Stabilizer Codes and Quantum Error Correction}},
	journal = {ArXiv e-prints},
	year = {1997},
	month = may,
	eprint = {quant-ph/9705052},
	doi = {10.48550/arXiv.quant-ph/9705052}
}

@article{Aaronson2004Nov,
	author = {Aaronson, Scott and Gottesman, Daniel},
	title = {{Improved simulation of stabilizer circuits}},
	journal = {Physical Review A},
	volume = {70},
	number = {5},
	pages = {052328},
	year = {2004},
	month = nov,
	publisher = {American Physical Society},
	doi = {10.1103/PhysRevA.70.052328}
}

@article{Bravyi2005Feb,
	author = {Bravyi, Sergey and Kitaev, Alexei},
	title = {{Universal quantum computation with ideal Clifford gates and noisy ancillas}},
	journal = {Physical Review A},
	volume = {71},
	number = {2},
	pages = {022316},
	year = {2005},
	month = feb,
	publisher = {American Physical Society},
	doi = {10.1103/PhysRevA.71.022316}
}

@article{Veitch2014Jan,
	author = {Veitch, Victor and Mousavian, S. A. Hamed and Gottesman, Daniel and Emerson, Joseph},
	title = {{The resource theory of stabilizer quantum computation}},
	journal = {New Journal of Physics},
	volume = {16},
	number = {1},
	pages = {013009},
	year = {2014},
	month = jan,
	issn = {1367-2630},
	publisher = {IOP Publishing},
	doi = {10.1088/1367-2630/16/1/013009}
}

@article{Leone2022Feb,
	author = {Leone, Lorenzo and Oliviero, Salvatore F. E. and Hamma, Alioscia},
	title = {{Stabilizer R{\ifmmode\backslash\else\textbackslash\fi}'enyi Entropy}},
	journal = {Physical Review Letters},
	volume = {128},
	number = {5},
	pages = {050402},
	year = {2022},
	month = feb,
	publisher = {American Physical Society},
	doi = {10.1103/PhysRevLett.128.050402}
}

@article{moudgalya2024,
  title = {{Symmetries as Ground States of Local Superoperators: Hydrodynamic Implications}},
  author = {Moudgalya, Sanjay and Motrunich, Olexei I.},
  journal = {PRX Quantum},
  volume = {5},
  issue = {4},
  pages = {040330},
  numpages = {41},
  year = {2024},
  month = {Nov},
  publisher = {American Physical Society},
  doi = {10.1103/PRXQuantum.5.040330},
  url = {https://link.aps.org/doi/10.1103/PRXQuantum.5.040330}
}

@article{khemani2020localization,
  author = {Khemani, Vedika and Hermele, Michael and Nandkishore, Rahul},
  title = {{Localization from Hilbert space shattering: From theory to physical realizations}},
  journal = {Phys. Rev. B},
  year = {2020},
  volume = {101},
  pages = {174204},
  doi = {10.1103/PhysRevB.101.174204},
  url = {https://link.aps.org/doi/10.1103/PhysRevB.101.174204}
}

@inbook{moudgalya2019thermalization,
  author = {Sanjay   Moudgalya  and  Abhinav   Prem  and  Rahul   Nandkishore  and  Nicolas   Regnault  and  B. Andrei   Bernevig },
  title = {{Thermalization and Its Absence within Krylov Subspaces of a Constrained Hamiltonian}},
  booktitle = {Memorial Volume for Shoucheng Zhang},
  pages = {147--209},
  doi = {10.1142/9789811231711_0009},
  url = {https://www.worldscientific.com/doi/abs/10.1142/9789811231711_0009},
  chapter = {7}
}

@article{moudgalya2020eta,
  author = {Moudgalya, Sanjay and Regnault, Nicolas and Bernevig, B. Andrei},
  title = {{$\ensuremath{\eta}$-pairing in Hubbard models: From spectrum generating algebras to quantum many-body scars}},
  journal = {Phys. Rev. B},
  year = {2020},
  volume = {102},
  pages = {085140},
  doi = {10.1103/PhysRevB.102.085140},
  url = {https://link.aps.org/doi/10.1103/PhysRevB.102.085140}
}

@article{odea2020from,
  author = {O'Dea, Nicholas and Burnell, Fiona and Chandran, Anushya and Khemani, Vedika},
  title = {{From tunnels to towers: Quantum scars from Lie algebras and $q$-deformed Lie algebras}},
  journal = {Phys. Rev. Research},
  year = {2020},
  volume = {2},
  pages = {043305},
  doi = {10.1103/PhysRevResearch.2.043305},
  url = {https://link.aps.org/doi/10.1103/PhysRevResearch.2.043305}
}

@article{ren2020quasisymmetry,
  author = {Jie Ren and Chenguang Liang and Chen Fang},
  title = {{Quasi-symmetry groups and many-body scar dynamics}},
  journal = {Phys. Rev. Lett.},
  year = {2021},
  volume = {126},
  pages = {120604},
  doi = {10.1103/PhysRevLett.126.120604},
  url = {https://link.aps.org/doi/10.1103/PhysRevLett.126.120604}
}

@article{perezgarcia2007matrix,
  author = {Perez-Garcia, D. and Verstraete, F. and Wolf, M. M. and Cirac, J. I.},
  title = {{Matrix Product State Representations}},
  journal = {Quantum Info. Comput.},
  year = {2007},
  volume = {7},
  number = {5},
  pages = {401--430}
}

@article{Li2024Dec,
	author = {Li, Zimu and Zheng, Han and Liu, Junyu and Jiang, Liang and Liu, Zi-Wen},
	title = {{Designs from Local Random Quantum Circuits with $\mathrm{SU}(d)$ Symmetry}},
	journal = {PRX Quantum},
	volume = {5},
	number = {4},
	pages = {040349},
	year = {2024},
	month = dec,
	publisher = {American Physical Society},
	doi = {10.1103/PRXQuantum.5.040349}
}

@article{morningstar2020kineticallyconstrained,
  author = {Morningstar, Alan and Khemani, Vedika and Huse, David A.},
  title = {{Kinetically constrained freezing transition in a dipole-conserving system}},
  journal = {Phys. Rev. B},
  year = {2020},
  volume = {101},
  pages = {214205},
  doi = {10.1103/PhysRevB.101.214205},
  url = {https://link.aps.org/doi/10.1103/PhysRevB.101.214205}
}

@article{choi2018emergent,
  author = {Choi, Soonwon and Turner, Christopher J. and Pichler, Hannes and Ho, Wen Wei and Michailidis, Alexios A. and Papi\ifmmode \acute{c}\else \'{c}\fi{}, Zlatko and Serbyn, Maksym and Lukin, Mikhail D. and Abanin, Dmitry A.},
  title = {{Emergent SU(2) Dynamics and Perfect Quantum Many-Body Scars}},
  journal = {Physical Review Letters},
  year = {2019},
  volume = {122},
  pages = {220603},
  doi = {10.1103/PhysRevLett.122.220603},
  url = {https://link.aps.org/doi/10.1103/PhysRevLett.122.220603}
}

@article{iadecola2020quantum,
  author = {Iadecola, Thomas and Schecter, Michael},
  title = {{Quantum many-body scar states with emergent kinetic constraints and finite-entanglement revivals}},
  journal = {Phys. Rev. B},
  year = {2020},
  volume = {101},
  pages = {024306},
  doi = {10.1103/PhysRevB.101.024306},
  url = {https://link.aps.org/doi/10.1103/PhysRevB.101.024306}
}

@article{serbyn2020review,
  author = {Serbyn, Maksym
and Abanin, Dmitry A.
and Papi{\'{c}}, Zlatko},
  title = {{Quantum many-body scars and weak breaking of ergodicity}},
  journal = {Nature Physics},
  year = {2021},
  volume = {17},
  number = {6},
  pages = {675--685},
  doi = {10.1038/s41567-021-01230-2}
}

@article{sala2020fragmentation,
  author = {Sala, Pablo and Rakovszky, Tibor and Verresen, Ruben and Knap, Michael and Pollmann, Frank},
  title = {{Ergodicity Breaking Arising from Hilbert Space Fragmentation in Dipole-Conserving Hamiltonians}},
  journal = {Phys. Rev. X},
  year = {2020},
  volume = {10},
  pages = {011047},
  doi = {10.1103/PhysRevX.10.011047},
  url = {https://link.aps.org/doi/10.1103/PhysRevX.10.011047}
}

@article{kitaev2003fault,
  author = {A.Yu. Kitaev},
  title = {{Fault-tolerant quantum computation by anyons}},
  journal = {Annals of Physics},
  year = {2003},
  volume = {303},
  number = {1},
  pages = {2--30},
  doi = {10.1016/S0003-4916(02)00018-0},
  url = {http://www.sciencedirect.com/science/article/pii/S0003491602000180}
}

@article{Zhou2019May,
	author = {Zhou, Tianci and Chen, Xiao},
	title = {{Operator dynamics in a Brownian quantum circuit}},
	journal = {Physical Review E},
	volume = {99},
	number = {5},
	pages = {052212},
	year = {2019},
	month = may,
	publisher = {American Physical Society},
	doi = {10.1103/PhysRevE.99.052212}
}

@article{moudgalya2022,
  author = {Moudgalya, Sanjay and Motrunich, Olexei I.},
  title = {{Hilbert Space Fragmentation and Commutant Algebras}},
  journal = {Phys. Rev. X},
  year = {2022},
  volume = {12},
  pages = {011050},
  doi = {10.1103/PhysRevX.12.011050},
  url = {https://link.aps.org/doi/10.1103/PhysRevX.12.011050}
}

@article{brandaoharrowhorodecki2016,
  author={Brandão, Fernando G. S. L. and Harrow, Aram W. and Horodecki, Michał},
  title={Local random quantum circuits are approximate polynomial-designs},
  journal={Communications in Mathematical Physics},
  volume={346},
  pages={397--434},
  year={2016}
}

@ARTICLE{liu2024unitary,
       author = {{Liu}, Hanqing and {Hulse}, Austin and {Marvian}, Iman},
        title = "{Unitary Designs from Random Symmetric Quantum Circuits}",
      journal = {arXiv e-prints},
         year = 2024,
        month = aug,
archivePrefix = {arXiv},
       eprint = {2408.14463},
 primaryClass = {quant-ph},
       adsurl = {https://ui.adsabs.harvard.edu/abs/2024arXiv240814463L}
}

@article{mitsuhashi2025unitary,
  title = {Unitary Designs of Symmetric Local Random Circuits},
  author = {Mitsuhashi, Yosuke and Suzuki, Ryotaro and Soejima, Tomohiro and Yoshioka, Nobuyuki},
  journal = {Phys. Rev. Lett.},
  volume = {134},
  issue = {18},
  pages = {180404},
  numpages = {8},
  year = {2025},
  month = {May},
  publisher = {American Physical Society},
  doi = {10.1103/PhysRevLett.134.180404},
  url = {https://link.aps.org/doi/10.1103/PhysRevLett.134.180404}
}

@article{sunderhauf2019quantum,
  author = {S{\"u}nderhauf, Christoph
and Piroli, Lorenzo
and Qi, Xiao-Liang
and Schuch, Norbert
and Cirac, J. Ignacio},
  title = {{Quantum chaos in the Brownian SYK model with large finite N : OTOCs and tripartite information}},
  journal = {Journal of High Energy Physics},
  year = {2019},
  volume = {2019},
  number = {11},
  pages = {38},
  doi = {10.1007/JHEP11(2019)038}
}

@article{gioia2025distinct,
  author = {{Gioia}, Lei and {Moudgalya}, Sanjay and {Motrunich}, Olexei I.},
  title = "{Distinct Types of Parent Hamiltonians for Quantum States: Insights from the $W$ State as a Quantum Many-Body Scar}",
  journal = {arXiv preprint arXiv:2510.24713},
  year = {2025},
  archiveprefix = {arXiv},
  primaryclass = {quant-ph},
  howpublished = {arXiv preprint arXiv:2510.24713}
}

@article{odea2026equalspacing,
  author = {{O'Dea}, Nicholas and {Gioia}, Lei and {Moudgalya}, Sanjay and {Motrunich}, Olexei I.},
  title = "{Locality forces equal energy spacing of quantum many-body scar towers}",
  journal = {arXiv preprint arXiv:2601.14206},
  year = {2026},
  archiveprefix = {arXiv},
  primaryclass = {quant-ph},
  howpublished = {arXiv preprint arXiv:2601.14206}
}

@article{bauer2017stochastic,
  author = {Michel Bauer and Denis Bernard and Tony Jin},
  title = {{Stochastic dissipative quantum spin chains (I) : Quantum fluctuating  discrete hydrodynamics}},
  journal = {SciPost Phys.},
  year = {2017},
  volume = {3},
  pages = {033},
  doi = {10.21468/SciPostPhys.3.5.033},
  url = {https://scipost.org/10.21468/SciPostPhys.3.5.033}
}

@article{xu2019locality,
  author = {Xu, Shenglong and Swingle, Brian},
  title = {{Locality, Quantum Fluctuations, and Scrambling}},
  journal = {Phys. Rev. X},
  year = {2019},
  volume = {9},
  pages = {031048},
  doi = {10.1103/PhysRevX.9.031048},
  url = {https://link.aps.org/doi/10.1103/PhysRevX.9.031048}
}

@article{lashkari2013towards,
  author = {Lashkari, Nima
and Stanford, Douglas
and Hastings, Matthew
and Osborne, Tobias
and Hayden, Patrick},
  title = {{Towards the fast scrambling conjecture}},
  journal = {Journal of High Energy Physics},
  year = {2013},
  volume = {2013},
  number = {4},
  pages = {22},
  doi = {10.1007/JHEP04(2013)022}
}

@article{AmbainisEmerson2007,
  author = {Ambainis, Andris and Emerson, Joseph},
  title = {Quantum t-designs: t-wise independence in the quantum world},
  journal = {Proc. IEEE CCC},
  year = {2007}
}

@article{Gross2007Designs,
  author = {Gross, David and Audenaert, Koenraad and Eisert, Jens},
  title = {Evenly distributed unitaries: On the structure of unitary designs},
  journal = {Journal of Mathematical Physics},
  volume = {48},
  pages = {052104},
  year = {2007}
}

@article{HarrowLow2009,
  author = {Harrow, Aram W. and Low, Richard A.},
  title = {Random quantum circuits are approximate 2-designs},
  journal = {Communications in Mathematical Physics},
  volume = {291},
  pages = {257--302},
  year = {2009}
}

@article{Dankert2009,
  author = {Dankert, Christoph and Cleve, Richard and Emerson, Joseph and Livine, Emmanuel},
  title = {Exact and approximate unitary 2-designs},
  journal = {Phys. Rev. A},
  volume = {80},
  pages = {012304},
  year = {2009}
}

@book{Eisenbud,
	author = {Eisenbud, David},
	title = {{Commutative Algebra}},
	journal = {SpringerLink},
	isbn = {978-1-4612-5350-1},
	publisher = {Springer},
	address = {New York, NY, USA},
	url = {https://link.springer.com/book/10.1007/978-1-4612-5350-1}
}

@article{Bernardi2018Dec,
	author = {Bernardi, Alessandra and Carlini, Enrico and Catalisano, Maria Virginia and Gimigliano, Alessandro and Oneto, Alessandro},
	title = {{The Hitchhiker Guide to: Secant Varieties and Tensor Decomposition}},
	journal = {Mathematics},
	volume = {6},
	number = {12},
	pages = {314},
	year = {2018},
	month = dec,
	issn = {2227-7390},
	publisher = {Multidisciplinary Digital Publishing Institute},
	doi = {10.3390/math6120314}
}

@ARTICLE{hunterjones2019unitary,
       author = {{Hunter-Jones}, Nicholas},
        title = "{Unitary designs from statistical mechanics in random quantum circuits}",
      journal = {arXiv e-prints},
         year = 2019,
        month = may,
archivePrefix = {arXiv},
       eprint = {1905.12053},
 primaryClass = {quant-ph},
       adsurl = {https://ui.adsabs.harvard.edu/abs/2019arXiv190512053H}
}

@article{ogunnaike2023unifying,
  author = {Ogunnaike, Olumakinde and Feldmeier, Johannes and Lee, Jong Yeon},
  title = {{Unifying Emergent Hydrodynamics and Lindbladian Low-Energy Spectra across Symmetries, Constraints, and Long-Range Interactions}},
  journal = {Phys. Rev. Lett.},
  year = {2023},
  volume = {131},
  pages = {220403},
  doi = {10.1103/PhysRevLett.131.220403},
  url = {https://link.aps.org/doi/10.1103/PhysRevLett.131.220403}
}

@article{vardhan_entanglement_2024,
  title = {{Entanglement dynamics from universal low-lying modes}},
  author = {Vardhan, Shreya and Moudgalya, Sanjay},
  journal = {Phys. Rev. B},
  volume = {113},
  issue = {1},
  pages = {014308},
  numpages = {40},
  year = {2026},
  month = {Jan},
  publisher = {American Physical Society},
  doi = {10.1103/prp6-y5hl},
  url = {https://link.aps.org/doi/10.1103/prp6-y5hl}
}

@article{moudgalya2022from,
  author = {Sanjay Moudgalya and Olexei I. Motrunich},
  title = {{From symmetries to commutant algebras in standard Hamiltonians}},
  journal = {Annals of Physics},
  year = {2023},
  volume = {455},
  pages = {169384},
  doi = {10.1016/j.aop.2023.169384},
  url = {https://www.sciencedirect.com/science/article/pii/S0003491623001707}
}

@article{moudgalya2022exhaustive,
  author = {{Moudgalya}, Sanjay and {Motrunich}, Olexei I.},
  title = {{Exhaustive Characterization of Quantum Many-Body Scars using Commutant Algebras}},
  year = {2024},
  journal = {Physical Review X},
  volume = {14},
  pages = {041069},
  doi = {10.1103/PhysRevX.14.041069},
  url = {https://doi.org/10.1103/PhysRevX.14.041069}
}

@article{moudgalya2021review,
  author = {Sanjay Moudgalya and B Andrei Bernevig and Nicolas Regnault},
  title = {{Quantum many-body scars and Hilbert space fragmentation: a review of exact results}},
  journal = {Reports on Progress in Physics},
  year = {2022},
  volume = {85},
  number = {8},
  pages = {086501},
  doi = {10.1088/1361-6633/ac73a0}
}

@inbook{papic2021review,
  author = "Papi{\'{c}}, Zlatko",
  title = "{Weak Ergodicity Breaking Through the Lens of Quantum Entanglement}",
  booktitle = "{Entanglement in Spin Chains: From Theory to Quantum Technology Applications}",
  year = "2022",
  pages = {341--395},
  url = "https://doi.org/10.1007/978-3-031-03998-0_13",
  editor = "Bayat, Abolfazl
and Bose, Sougato
and Johannesson, Henrik"
}

@article{chandran2022review,
  author = {Chandran, Anushya and Iadecola, Thomas and Khemani, Vedika and Moessner, Roderich},
  title = {{Quantum Many-Body Scars: A Quasiparticle Perspective}},
  journal = {Annual Review of Condensed Matter Physics},
  year = {2023},
  volume = {14},
  number = {1},
  pages = {443--469},
  doi = {10.1146/annurev-conmatphys-031620-101617}
}

@article{hu2023spontaneous,
  author = {Hu, Yaozong and Watanabe, Haruki},
  title = {{Spontaneous symmetry breaking without ground state degeneracy in generalized $N$-state clock model}},
  journal = {Phys. Rev. B},
  year = {2023},
  volume = {107},
  pages = {195139},
  doi = {10.1103/PhysRevB.107.195139},
  url = {https://link.aps.org/doi/10.1103/PhysRevB.107.195139}
}

@article{couvreur2022matrix,
  author = {{Couvreur}, Romain and {Lootens}, Laurens and {Verstraete}, Frank},
  title = "{Matrix quantum groups as matrix product operator representations of Lie groups}",
  journal = {arXiv preprint arXiv:2202.06937},
  year = {2022},
  pages = {arXiv:2202.06937},}

@article{Lessa2025Mar,
	author = {Lessa, Leonardo A. and Ma, Ruochen and Zhang, Jian-Hao and Bi, Zhen and Cheng, Meng and Wang, Chong},
	title = {{Strong-to-Weak Spontaneous Symmetry Breaking in Mixed Quantum States}},
	journal = {PRX Quantum},
	volume = {6},
	number = {1},
	pages = {010344},
	year = {2025},
	month = mar,
	publisher = {American Physical Society},
	doi = {10.1103/PRXQuantum.6.010344}
}

@article{lootens2021dualities,
  author = {{Lootens}, Laurens and {Delcamp}, Clement and {Ortiz}, Gerardo and {Verstraete}, Frank},
  title = "{Dualities in one-dimensional quantum lattice models: symmetric Hamiltonians and matrix product operator intertwiners}",
  year = {2023},
  journal = {PRX Quantum},
  volume = {4},
  pages = {020357},
  doi = {10.1103/PRXQuantum.4.020357},
  url = {https://doi.org/10.1103/PRXQuantum.4.020357}
}

@article{moudgalya2023numerical,
  author = {Moudgalya, Sanjay and Motrunich, Olexei I.},
  title = {{Numerical methods for detecting symmetries and commutant algebras}},
  journal = {Phys. Rev. B},
  year = {2023},
  volume = {107},
  pages = {224312},
  doi = {10.1103/PhysRevB.107.224312},
  url = {https://link.aps.org/doi/10.1103/PhysRevB.107.224312}
}

@article{gross2021clifford,
  title={Schur-Weyl duality for the Clifford group with applications: Property testing, a robust Hudson theorem, and de Finetti representations},
  author={Gross, David and Nezami, Sepehr and Walter, Michael and Eisert, Jens},
  journal={Communications in Mathematical Physics},
  volume={385},
  pages={1325--1377},
  year={2021},
  arxiv={arXiv:1908.06036}
}

@article{webb2016clifford,
  title={The Clifford group forms a unitary 3-design},
  author={Webb, Zak},
  journal={Quantum Information and Computation},
  volume={16},
  number={15-16},
  pages={1379--1400},
  year={2016}
}

@article{zhu2017multiclifford,
  title={Multiqubit Clifford groups are unitary 3-designs},
  author={Zhu, Huangjun},
  journal={Physical Review A},
  volume={96},
  number={6},
  pages={062336},
  year={2017}
}

@article{bittel2025clifford,
  title={A complete theory of the Clifford commutant},
  author={Bittel, Lennart and Eisert, Jens and Leone, Lorenzo and Mele, Antonio A. and Oliviero, Salvatore F. E.},
  journal={arXiv preprint arXiv:2504.12263},
  year={2025}
}

@article{lastres2026,
  title = {{Nonuniversality from conserved superoperators in unitary circuits}},
  author = {Lastres, Marco and Pollmann, Frank and Moudgalya, Sanjay},
  journal = {Phys. Rev. B},
  volume = {113},
  issue = {1},
  pages = {014310},
  numpages = {33},
  year = {2026},
  month = {Jan},
  publisher = {American Physical Society},
  doi = {10.1103/8jfm-l4ml},
  url = {https://link.aps.org/doi/10.1103/8jfm-l4ml}
}

@article{lootens2021MPO,
  author = {Laurens Lootens and Jürgen Fuchs and Jutho Haegeman and Christoph Schweigert and Frank Verstraete},
  title = {{Matrix product operator symmetries and intertwiners in string-nets with  domain walls}},
  journal = {SciPost Phys.},
  year = {2021},
  volume = {10},
  pages = {53},
  doi = {10.21468/SciPostPhys.10.3.053},
  url = {https://scipost.org/10.21468/SciPostPhys.10.3.053}
}

@article{movassagh2010unfrustrated,
  author = {Movassagh, Ramis and Farhi, Edward and Goldstone, Jeffrey and Nagaj, Daniel and Osborne, Tobias J. and Shor, Peter W.},
  title = {{Unfrustrated qudit chains and their ground states}},
  journal = {Phys. Rev. A},
  year = {2010},
  volume = {82},
  pages = {012318},
  doi = {10.1103/PhysRevA.82.012318},
  url = {https://link.aps.org/doi/10.1103/PhysRevA.82.012318}
}

@article{guardado2020subdiffusion,
  author = {Guardado-Sanchez, Elmer and Morningstar, Alan and Spar, Benjamin M. and Brown, Peter T. and Huse, David A. and Bakr, Waseem S.},
  title = {{Subdiffusion and Heat Transport in a Tilted Two-Dimensional {Fermi-Hubbard} System}},
  journal = {Phys. Rev. X},
  year = {2020},
  volume = {10},
  pages = {011042},
  doi = {10.1103/PhysRevX.10.011042},
  url = {https://link.aps.org/doi/10.1103/PhysRevX.10.011042}
}

@article{cirac2021matrix,
  author = {Cirac, J. Ignacio and P\'erez-Garc\'{\i}a, David and Schuch, Norbert and Verstraete, Frank},
  title = {{Matrix product states and projected entangled pair states: Concepts, symmetries, theorems}},
  journal = {Rev. Mod. Phys.},
  year = {2021},
  volume = {93},
  pages = {045003},
  doi = {10.1103/RevModPhys.93.045003},
  url = {https://link.aps.org/doi/10.1103/RevModPhys.93.045003}
}

@article{aklt1987rigorous,
  author = {Affleck, Ian and Kennedy, Tom and Lieb, Elliott H. and Tasaki, Hal},
  title = {{Rigorous results on valence-bond ground states in antiferromagnets}},
  journal = {Physical Review Letters},
  year = {1987},
  volume = {59},
  number = {7},
  pages = {799--802},
  doi = {10.1103/PhysRevLett.59.799},
  url = {https://link.aps.org/doi/10.1103/PhysRevLett.59.799}
}

@article{aasen2016topological,
  author = {David Aasen and Roger S K Mong and Paul Fendley},
  title = {{Topological defects on the lattice: I. The Ising model}},
  journal = {Journal of Physics A: Mathematical and Theoretical},
  year = {2016},
  volume = {49},
  number = {35},
  pages = {354001},
  doi = {10.1088/1751-8113/49/35/354001}
}

@article{aasen2020topological,
  author = {{Aasen}, David and {Fendley}, Paul and {Mong}, Roger S.~K.},
  title = "{Topological Defects on the Lattice: Dualities and Degeneracies}",
  journal = {arXiv preprint arXiv:2008.08598},
  year = {2020},
  eprint = {2008.08598},
  archiveprefix = {arXiv},
  primaryclass = {cond-mat.stat-mech},
  howpublished = {arXiv preprint arXiv:2008.08598}
}

@book{d2007introduction,
	title={Introduction to Quantum Control and Dynamics},
	author={D'Alessandro, D.},
	isbn={9781584888833},
	series={Chapman \& Hall/CRC Applied Mathematics \& Nonlinear Science},
	year={2007},
	publisher={CRC Press},
	edition={1},
	pages={81-82}
}

@article{enriched-phases,
	title = {Symmetry enriched phases of quantum circuits},
	journal = {Annals of Physics},
	volume = {435},
	pages = {168618},
	year = {2021},
	note = {Special issue on Philip W. Anderson},
	issn = {0003-4916},
	doi = {https://doi.org/10.1016/j.aop.2021.168618},
	url = {https://www.sciencedirect.com/science/article/pii/S0003491621002244},
	author = {Yimu Bao and Soonwon Choi and Ehud Altman}
}

@article{fava2024,
	title={Monitored fermions with conserved ${U}(1)$ charge},
	volume={6},
	ISSN={2643-1564},
	url={http://dx.doi.org/10.1103/PhysRevResearch.6.043246},
	DOI={10.1103/physrevresearch.6.043246},
	number={4},
	journal={Physical Review Research},
	publisher={American Physical Society (APS)},
	author={Fava, Michele and Piroli, Lorenzo and Bernard, Denis and Nahum, Adam},
	year={2024},
	month=dec
}

@article{swann2025,
	title = {Spacetime picture for entanglement generation in noisy fermion chains},
	author = {Swann, Tobias and Bernard, Denis and Nahum, Adam},
	journal = {Phys. Rev. B},
	volume = {112},
	issue = {6},
	pages = {064301},
	numpages = {23},
	year = {2025},
	month = {Aug},
	publisher = {American Physical Society},
	doi = {10.1103/PhysRevB.112.064301},
	url = {https://link.aps.org/doi/10.1103/PhysRevB.112.064301}
}

@article{hearth2025unitary,
  title = {Unitary $k$-Designs from Random Number-Conserving Quantum Circuits},
  author = {Hearth, Sumner N. and Flynn, Michael O. and Chandran, Anushya and Laumann, Chris R.},
  journal = {Phys. Rev. X},
  volume = {15},
  issue = {2},
  pages = {021022},
  numpages = {23},
  year = {2025},
  month = {Apr},
  publisher = {American Physical Society},
  doi = {10.1103/PhysRevX.15.021022},
  url = {https://link.aps.org/doi/10.1103/PhysRevX.15.021022}
}

@article{generalized-coher-st,
	author = "Perelomov, A. M.",
	title = "{Coherent states for arbitrary lie groups}",
	doi = "10.1007/BF01645091",
	journal = "Commun. Math. Phys.",
	volume = "26",
	pages = "222--236",
	year = "1972"
}

@book{Cox2025,
	author = {Cox, David A. and Little, John and O'Shea, Donal},
	title = {{Ideals, Varieties, and Algorithms}},
	journal = {SpringerLink},
	year = {2025},
	isbn = {978-3-031-91841-4},
	publisher = {Springer Nature Switzerland},
	address = {Cham, Switzerland},
	url = {https://link.springer.com/book/10.1007/978-3-031-91841-4}
}

@article{Mele2024introductiontohaar,
  doi = {10.22331/q-2024-05-08-1340},
  url = {https://doi.org/10.22331/q-2024-05-08-1340},
  title = {Introduction to {H}aar {M}easure {T}ools in {Q}uantum {I}nformation: {A} {B}eginner's {T}utorial},
  author = {Mele, Antonio Anna},
  journal = {{Quantum}},
  issn = {2521-327X},
  publisher = {{Verein zur F{\"{o}}rderung des Open Access Publizierens in den Quantenwissenschaften}},
  volume = {8},
  pages = {1340},
  month = may,
  year = {2024}
}

@article{moudgalya2021spectral,
  title = {Spectral statistics in constrained many-body quantum chaotic systems},
  author = {Moudgalya, Sanjay and Prem, Abhinav and Huse, David A. and Chan, Amos},
  journal = {Phys. Rev. Res.},
  volume = {3},
  issue = {2},
  pages = {023176},
  numpages = {27},
  year = {2021},
  month = {Jun},
  publisher = {American Physical Society},
  doi = {10.1103/PhysRevResearch.3.023176},
  url = {https://link.aps.org/doi/10.1103/PhysRevResearch.3.023176}
}

@article{Agarwal_2022,
   title={Emergent symmetry in Brownian SYK models and charge dependent scrambling},
   volume={2022},
   ISSN={1029-8479},
   url={http://dx.doi.org/10.1007/JHEP02(2022)045},
   DOI={10.1007/jhep02(2022)045},
   number={2},
   journal={Journal of High Energy Physics},
   publisher={Springer Science and Business Media LLC},
   author={Agarwal, Lakshya and Xu, Shenglong},
   year={2022},
   month=feb }

@article{PhysRevX.15.021020,
  title = {Theory of Free Fermions Dynamics under Partial Postselected Monitoring},
  author = {Leung, Chun Y. and Meidan, Dganit and Romito, Alessandro},
  journal = {Phys. Rev. X},
  volume = {15},
  issue = {2},
  pages = {021020},
  numpages = {30},
  year = {2025},
  month = {Apr},
  publisher = {American Physical Society},
  doi = {10.1103/PhysRevX.15.021020},
  url = {https://link.aps.org/doi/10.1103/PhysRevX.15.021020}
}

@Article{10.21468/SciPostPhys.15.4.175,
	title={{Exact entanglement in the driven quantum symmetric simple exclusion process}},
	author={Denis Bernard and Ludwig Hruza},
	journal={SciPost Phys.},
	volume={15},
	pages={175},
	year={2023},
	publisher={SciPost},
	doi={10.21468/SciPostPhys.15.4.175},
	url={https://scipost.org/10.21468/SciPostPhys.15.4.175},
}

@article{Bernard_2021,
   title={Solution to the Quantum Symmetric Simple Exclusion Process: The Continuous Case},
   volume={384},
   ISSN={1432-0916},
   url={http://dx.doi.org/10.1007/s00220-021-04087-x},
   DOI={10.1007/s00220-021-04087-x},
   number={2},
   journal={Communications in Mathematical Physics},
   publisher={Springer Science and Business Media LLC},
   author={Bernard, Denis and Jin, Tony},
   year={2021},
   month=apr, pages={1141–1185} }

@misc{swann2026continuummechanicsentanglementnoisy,
      title={Continuum mechanics of entanglement in noisy interacting fermion chains}, 
      author={Tobias Swann and Adam Nahum},
      year={2026},
      eprint={2601.21134},
      archivePrefix={arXiv},
      primaryClass={cond-mat.stat-mech},
      url={https://arxiv.org/abs/2601.21134}, 
}

@article{Zhang2022universal,
  doi = {10.22331/q-2022-05-27-723},
  url = {https://doi.org/10.22331/q-2022-05-27-723},
  title = {Universal {E}ntanglement {T}ransitions of {F}ree {F}ermions with {L}ong-range {N}on-unitary {D}ynamics},
  author = {Zhang, Pengfei and Liu, Chunxiao and Jian, Shao-Kai and Chen, Xiao},
  journal = {{Quantum}},
  issn = {2521-327X},
  publisher = {{Verein zur F{\"{o}}rderung des Open Access Publizierens in den Quantenwissenschaften}},
  volume = {6},
  pages = {723},
  month = may,
  year = {2022}
}

@article{lastres2026geometryfreefermioncommutants,
	author = {Lastres, Marco and Moudgalya, Sanjay},
	title = {{Geometry of Free Fermion Commutants}},
	journal = {arXiv e-prints},
	year = {2026},
	month = apr,
	doi = {10.48550/arXiv.2604.05031}
}

@article{McCulloch_2023,
	title={Full Counting Statistics of Charge in Chaotic Many-Body Quantum Systems},
	volume={131},
	ISSN={1079-7114},
	url={http://dx.doi.org/10.1103/PhysRevLett.131.210402},
	DOI={10.1103/physrevlett.131.210402},
	number={21},
	journal={Physical Review Letters},
	publisher={American Physical Society (APS)},
	author={McCulloch, Ewan and De Nardis, Jacopo and Gopalakrishnan, Sarang and Vasseur, Romain},
	year={2023},
	month=Nov
}

@article{Masaoka2024Nov,
	author = {Masaoka, Rintaro and Soejima, Tomohiro and Watanabe, Haruki},
	title = {{Quadratic dispersion relations in gapless frustration-free systems}},
	journal = {Physical Review B},
	volume = {110},
	number = {19},
	pages = {195140},
	year = {2024},
	month = nov,
	publisher = {American Physical Society},
	doi = {10.1103/PhysRevB.110.195140}
}

@article{PhysRevB.108.054307,
  title = {Critical phase and spin sharpening in SU(2)-symmetric monitored quantum circuits},
  author = {Majidy, Shayan and Agrawal, Utkarsh and Gopalakrishnan, Sarang and Potter, Andrew C. and Vasseur, Romain and Halpern, Nicole Yunger},
  journal = {Phys. Rev. B},
  volume = {108},
  issue = {5},
  pages = {054307},
  numpages = {13},
  year = {2023},
  month = {Aug},
  publisher = {American Physical Society},
  doi = {10.1103/PhysRevB.108.054307},
  url = {https://link.aps.org/doi/10.1103/PhysRevB.108.054307}
}

@article{castelnovo2005rk,
title = "{From quantum mechanics to classical statistical physics: Generalized Rokhsar-Kivelson Hamiltonians and the Stochastic Matrix Form decomposition}",
journal = "Annals of Physics",
volume = "318",
number = "2",
pages = "316 - 344",
year = "2005",
issn = "0003-4916",
doi = "https://doi.org/10.1016/j.aop.2005.01.006",
url = "http://www.sciencedirect.com/science/article/pii/S0003491605000096",
author = "Claudio Castelnovo and Claudio Chamon and Christopher Mudry and Pierre Pujol"
}

@ARTICLE{delacretaz2026quantum,
       author = {{Delacretaz}, Luca V. and {Gorbenko}, Victor and {Wang}, Jiaozi and {Zan}, Bernardo and {Zhabin}, Aleksandr},
        title = "{Hydrodynamic tails in chaotic spin chains with quantum group symmetry}",
      journal = {arXiv e-prints arXiv:2606.20850},
         year = 2026,
        month = jun,
}

@ARTICLE{ziereis2025swssb,
       author = {{Ziereis}, Niklas and {Moudgalya}, Sanjay and {Knap}, Michael},
        title = "{Strong-to-Weak Symmetry Breaking Phases in Steady States of Quantum Operations}",
      journal = {arXiv e-prints arXiv:2509.09669},
         year = 2025,
        month = sep
}

@ARTICLE{moudgalya2026szm,
       author = {{Moudgalya}, Sanjay and {Motrunich}, Olexei I.},
        title = "{Strong Zero Modes via Commutant Algebras}",
      journal = {arXiv e-prints arXiv:2603.02326},
          doi = {10.48550/arXiv.2603.02326},
}

@article{michailidis2020slow,
  title = {Slow Quantum Thermalization and Many-Body Revivals from Mixed Phase Space},
  author = {Michailidis, A. A. and Turner, C. J. and Papi{\ifmmode \acute{c}\else \'{c}\fi{}}, Z. and Abanin, D. A. and Serbyn, M.},
  journal = {Phys. Rev. X},
  volume = {10},
  issue = {1},
  pages = {011055},
  numpages = {28},
  year = {2020},
  month = {Mar},
  publisher = {American Physical Society},
  doi = {10.1103/PhysRevX.10.011055},
  url = {https://link.aps.org/doi/10.1103/PhysRevX.10.011055}
}

@article{ljubotina2022optimal,
  title = {Optimal Steering of Matrix Product States and Quantum Many-Body Scars},
  author = {Ljubotina, Marko and Roos, Barbara and Abanin, Dmitry A. and Serbyn, Maksym},
  journal = {PRX Quantum},
  volume = {3},
  issue = {3},
  pages = {030343},
  numpages = {24},
  year = {2022},
  month = {Sep},
  publisher = {American Physical Society},
  doi = {10.1103/PRXQuantum.3.030343},
  url = {https://link.aps.org/doi/10.1103/PRXQuantum.3.030343}
}

@article{petrova2025finding,
  title = {Finding Periodic Orbits in Projected Quantum Many-Body Dynamics},
  author = {Petrova, Elena and Ljubotina, Marko and Yaln{\ifmmode \imath \else \i \fi{}}z, G{\"o}khan and Serbyn, Maksym},
  journal = {PRX Quantum},
  volume = {6},
  issue = {4},
  pages = {040333},
  numpages = {25},
  year = {2025},
  month = {Nov},
  publisher = {American Physical Society},
  doi = {10.1103/tldp-kvkd},
  url = {https://link.aps.org/doi/10.1103/tldp-kvkd}
}

@article{ho2019periodic,
  title = {Periodic Orbits, Entanglement, and Quantum Many-Body Scars in Constrained Models: Matrix Product State Approach},
  author = {Ho, Wen Wei and Choi, Soonwon and Pichler, Hannes and Lukin, Mikhail D.},
  journal = {Phys. Rev. Lett.},
  volume = {122},
  issue = {4},
  pages = {040603},
  numpages = {6},
  year = {2019},
  month = {Jan},
  publisher = {American Physical Society},
  doi = {10.1103/PhysRevLett.122.040603},
  url = {https://link.aps.org/doi/10.1103/PhysRevLett.122.040603}
}

@article{vanderstraeten2019tangent,
	title = {Tangent-space methods for uniform matrix product states},
	pages = {7},
	author = {Vanderstraeten, Laurens and Haegeman, Jutho and Verstraete, Frank},
	journal = {SciPost Phys. Lect. Notes},
	year = {2019},
	publisher = {SciPost},
	doi = {10.21468/SciPostPhysLectNotes.7},
	url = {https://scipost.org/10.21468/SciPostPhysLectNotes.7}
}

@article{Lastres2026Aug,
	author = {Lastres, Marco and Moudgalya, Sanjay},
	title = {{Geometry of Noisy Quantum Many-Body Dynamics with Continuous Symmetries: Entanglement and Correlations}},
	journal = {arXiv e-prints},
	year = {2026},
	month = aug,
	doi = {10.48550/arXiv.2608.11297}
}

@misc{zenodoalgebranotebooks,
  author = {Lastres, Marco and Moudgalya, Sanjay},
  title = {{The Algebraic Geometry of Frustration-Free Ferromagnets: From Ground State Manifolds to Unitary Designs}},
  month = dec,
  year = {2026},
  publisher = {Zenodo},
  doi = {10.5281/zenodo.25498307}
}

@manual{sagemath,
    label        = {Sag95},
    author       = {{The Sage Developers}},
    title        = {{S}age{M}ath, the {S}age {M}athematics {S}oftware {S}ystem},
    url          = {https://www.sagemath.org},
    version      = {9.5},
    year         = {2022},
    note         = {DOI 10.5281/zenodo.6259615},
}

@book{Tasaki,
	author = {Tasaki, Hal},
	title = {{Physics and Mathematics of Quantum Many-Body Systems}},
	journal = {SpringerLink},
	isbn = {978-3-030-41265-4},
	publisher = {Springer International Publishing},
	address = {Cham, Switzerland},
	url = {https://link.springer.com/book/10.1007/978-3-030-41265-4}
}

@article{Affleck1988Sep,
	author = {Affleck, Ian and Kennedy, Tom and Lieb, Elliott H. and Tasaki, Hal},
	title = {{Valence bond ground states in isotropic quantum antiferromagnets}},
	journal = {Communications in Mathematical Physics},
	volume = {115},
	number = {3},
	pages = {477--528},
	year = {1988},
	month = sep,
	issn = {0010-3616},
	publisher = {Springer Science and Business Media},
	doi = {10.1007/BF01218021}
}

@article{Fannes1992Mar,
	author = {Fannes, M. and Nachtergaele, B. and Werner, R. F.},
	title = {{Finitely correlated states on quantum spin chains}},
	journal = {Communications in Mathematical Physics},
	volume = {144},
	number = {3},
	pages = {443--490},
	year = {1992},
	month = mar,
	issn = {0010-3616},
	publisher = {Springer Science and Business Media},
	doi = {10.1007/BF02099178}
}

@article{Knabe1988Aug,
	author = {Knabe, Stefan},
	title = {{Energy gaps and elementary excitations for certain VBS-quantum antiferromagnets}},
	journal = {Journal of Statistical Physics},
	volume = {52},
	number = {3-4},
	pages = {627--638},
	year = {1988},
	month = aug,
	issn = {0022-4715},
	publisher = {Springer Science and Business Media},
	doi = {10.1007/BF01019721}
}

@article{Nachtergaele1996Feb,
	author = {Nachtergaele, Bruno},
	title = {{The spectral gap for some spin chains with discrete symmetry breaking}},
	journal = {Communications in Mathematical Physics},
	volume = {175},
	number = {3},
	pages = {565--606},
	year = {1996},
	month = feb,
	issn = {0010-3616},
	publisher = {Springer Science and Business Media},
	doi = {10.1007/BF02099509}
}

@article{Gosset2016Sep,
	author = {Gosset, David and Mozgunov, Evgeny},
	title = {{Local gap threshold for frustration-free spin systems}},
	journal = {Journal of Mathematical Physics},
	volume = {57},
	number = {9},
	pages = {091901},
	year = {2016},
	month = sep,
	issn = {0022-2488},
	publisher = {AIP Publishing},
	doi = {10.1063/1.4962337}
}

@article{Lemm2019May,
	author = {Lemm, Marius and Mozgunov, Evgeny},
	title = {{Spectral gaps of frustration-free spin systems with boundary}},
	journal = {Journal of Mathematical Physics},
	volume = {60},
	number = {5},
	pages = {051901},
	year = {2019},
	month = may,
	issn = {0022-2488},
	publisher = {AIP Publishing},
	doi = {10.1063/1.5089773}
}

@article{Lemm2025Aug,
	author = {Lemm, Marius and Lucia, Angelo},
	title = {{On the critical finite-size gap scaling for frustration-free Hamiltonians}},
	journal = {Reviews in Mathematical Physics},
	volume = {37},
	number = {07},
	pages = {2550015},
	year = {2025},
	month = aug,
	issn = {0129-055X},
	publisher = {World Scientific Pub Co Pte},
	doi = {10.1142/S0129055X25500151}
}

@article{Masaoka2025Dec,
	author = {Masaoka, Rintaro and Soejima, Tomohiro and Watanabe, Haruki},
	title = {{Rigorous Lower Bound on Dynamical Exponents in Gapless Frustration-Free Systems}},
	journal = {Physical Review X},
	volume = {15},
	number = {4},
	pages = {041050},
	year = {2025},
	month = dec,
	issn = {2160-3308},
	publisher = {American Physical Society},
	doi = {10.1103/d4c4-5p2r}
}

@article{Bravyi2006Feb,
	author = {Bravyi, Sergey},
	title = {{Efficient algorithm for a quantum analogue of 2-SAT}},
	journal = {ArXiv e-prints},
	year = {2006},
	month = feb,
	eprint = {quant-ph/0602108}
}

@article{Laumann2010Jun,
	author = {Laumann, C. R. and L\"{a}uchli, A. M. and Moessner, R. and Scardicchio, A. and Sondhi, S. L.},
	title = {{Product, generic, and random generic quantum satisfiability}},
	journal = {Physical Review A},
	volume = {81},
	number = {6},
	pages = {062345},
	year = {2010},
	month = jun,
	issn = {1050-2947},
	publisher = {American Physical Society},
	doi = {10.1103/PhysRevA.81.062345}
}

@article{Sattath2016Jun,
	author = {Sattath, Or and Morampudi, Siddhardh C. and Laumann, Chris R. and Moessner, Roderich},
	title = {{When a local Hamiltonian must be frustration-free}},
	journal = {Proceedings of the National Academy of Sciences},
	volume = {113},
	number = {23},
	pages = {6433--6437},
	year = {2016},
	month = jun,
	issn = {0027-8424},
	publisher = {National Academy of Sciences},
	doi = {10.1073/pnas.1519833113}
}

@article{Shiraishi2026Nov,
	author = {Shiraishi, Naoto},
	title = {{Frustration-freeness is decidable but unprovable}},
	journal = {ArXiv e-prints},
	year = {2026},
	month = nov,
	eprint = {2611.07337}
}

@article{deBeaudrap2010Aug,
	author = {de Beaudrap, N. and Ohliger, M. and Osborne, T. J. and Eisert, J.},
	title = {{Solving Frustration-Free Spin Systems}},
	journal = {Physical Review Letters},
	volume = {105},
	number = {6},
	pages = {060504},
	year = {2010},
	month = aug,
	issn = {0031-9007},
	publisher = {American Physical Society},
	doi = {10.1103/PhysRevLett.105.060504}
}

@article{Ji2011Oct,
	author = {Ji, Zhengfeng and Wei, Zhaohui and Zeng, Bei},
	title = {{Complete characterization of the ground-space structure of two-body frustration-free Hamiltonians for qubits}},
	journal = {Physical Review A},
	volume = {84},
	number = {4},
	pages = {042338},
	year = {2011},
	month = oct,
	issn = {1050-2947},
	publisher = {American Physical Society},
	doi = {10.1103/PhysRevA.84.042338}
}

@article{Bravyi2015Jun,
	author = {Bravyi, Sergey and Gosset, David},
	title = {{Gapped and gapless phases of frustration-free spin-12 chains}},
	journal = {Journal of Mathematical Physics},
	volume = {56},
	number = {6},
	pages = {061902},
	year = {2015},
	month = jun,
	issn = {0022-2488},
	publisher = {AIP Publishing},
	doi = {10.1063/1.4922508}
}

@article{Bravyi2012Nov,
	author = {Bravyi, Sergey and Caha, Libor and Movassagh, Ramis and Nagaj, Daniel and Shor, Peter W.},
	title = {{Criticality without Frustration for Quantum Spin-1 Chains}},
	journal = {Physical Review Letters},
	volume = {109},
	number = {20},
	pages = {207202},
	year = {2012},
	month = nov,
	issn = {0031-9007},
	publisher = {American Physical Society},
	doi = {10.1103/PhysRevLett.109.207202}
}

@article{Movassagh2016Nov,
	author = {Movassagh, Ramis and Shor, Peter W.},
	title = {{Supercritical entanglement in local systems: Counterexample to the area law for quantum matter}},
	journal = {Proceedings of the National Academy of Sciences},
	volume = {113},
	number = {47},
	pages = {13278--13282},
	year = {2016},
	month = nov,
	issn = {0027-8424},
	publisher = {National Academy of Sciences},
	doi = {10.1073/pnas.1605716113}
}

@article{Wang2026Oct,
	author = {Wang, He-Ran and Gotta, Lorenzo and Moudgalya, Sanjay},
	title = {{Exhaustive Construction of Generalized Parent Hamiltonians for Matrix Product States}},
	journal = {ArXiv e-prints},
	year = {2026},
	month = oct,
	eprint = {2611.00203},
	doi = {10.48550/arXiv.2611.00203}
}

\end{document}